\documentclass[aps,prx,superscriptaddress,floatfix, 10pt, twocolumn]{revtex4-2}
\usepackage{amsmath,amsfonts,amssymb,graphics,graphicx,epsfig,color,times,bbm}
\usepackage{subfigure}
\usepackage{float}
\usepackage{booktabs}
\usepackage{dcolumn}
\usepackage{array}
\usepackage{multirow}

\usepackage[hidelinks]{hyperref}
\usepackage[mathlines]{lineno}

\providecommand{\Tr}{\operatorname{Tr}}
\providecommand{\supp}{\operatorname{supp}}
\providecommand{\Fid}{F}
\newcommand{\RNum}[1]{\uppercase\expandafter{\romannumeral #1\relax}}

\begin{document}
	
	\title{One-Shot Quantum Classification Rooted in Quantum State Discrimination: Under what conditions does quantum coherence become significant?}
	
	\author{Yu Huang}
	\affiliation{School of Physics, Anhui University, Hefei, 230601, China}
	\author{Jun Zhang}
	\affiliation{School of Physics, Anhui University, Hefei, 230601, China}		
	\author{Ming Yang}
	\email{mingyang@ahu.edu.cn}
	\affiliation{School of Physics, Anhui University, Hefei, 230601, China}
	\affiliation{Leibniz International Joint Research Center of Materials Sciences of Anhui Province, Anhui University, Hefei, 230601, China}

	\begin{abstract}

	A measurement of quantum data returns one outcome and consumes the copy that produced it: one shot, no second chance. What a classifier can certify from that single shot is fixed not by the states alone but by what accompanies them, so the input must be declared before any sharp claim can be made. We develop the exact one-shot theory of this layer. Certainty is possible if and only if the opposite-class states have orthogonal supports, and no circuit, ancilla, or copy number evades the criterion. Records---physical registers accompanying the sample---can carry certainty in. The record function enables all the data to be stored in a single state, eliminating the need for multiple data inputs. When their resolution is incomplete the optimal error remains a closed-form function of the input's invariants, computed blockwise over record values and bounded below by the label information the input carries. Block-diagonal readouts, classical direct measurement being the extreme case, fall short of the coherent optimum by a dephasing gap whose closed form we give. Furthermore, on an explicitly characterized family of inputs they stay at the uninformed guess at every sample size(classical direct measurement), while one quantum joint measurement decides with certainty(coherence). Because the laws are exact they are testable: finitely many calibration copies bracket the bound of a declared input, an error below it witnesses an undeclared channel, and a leak of relative weight $\lambda$ is detected from $\Theta(\lambda^{-2}\varepsilon^{-1})$ scored outcomes, a scaling we prove optimal. The same framework gives a theoretical account of why demonstrated quantum learning advantages have so far required quantum data---coherent records are what classical data cannot carry---and, applied to oracle queries, it identifies the Deutsch--Jozsa promise problem as the minimal instance of one-shot certainty.

	\end{abstract}

	\maketitle

	\section{Introduction}\label{sec:intro}

	Every instance in quantum classification is measured only once: the system is gone after the measurement, so a quantum classifier must decide from a single outcome. What one-shot can decide, and what carries the deciding information, is therefore the central question.

	Quantum machine learning has become an experimental discipline: variational circuits are trained as classifiers, quantum kernels are evaluated on near-term devices, and protocols are designed around the quantum data that experiments can actually provide \cite{cerezo2021,farhi2018,havlicek2019,schuld2019,huang2022}. In much of this practice the quantum character of the data is carried entirely by the input: encodings are fixed, and the readout tends to classical direct measurement (computational-basis sampling and Pauli averages) whose statistics are those of a classical record. Assessments of what such algorithms gain are usually made at the level of the model (expressivity, trainability, optimization landscapes) while the quantum properties that distinguish the data themselves enter those assessments informally such as the geometry of state space, the records left by coherent preparation, the coherence carried into the quantum classifier \cite{huang2021}.

	The analysis below concerns a layer that precedes the model: the input as presented to the measurement (the object together with whatever accompanies it). What can that single shot certify about its origin, and which part of the information is carried by the input itself rather than created by the circuit that reads it? These questions belong to the convex geometry of state discrimination. Because they are one-shot and admit no averaging, the resulting laws are exact. Therefore, a quantum classifier is the simplest instance of these two questions.

	A quantum classifier answers a physical question: given a single copy of a state from one of two known sources, which one produced it? This is the setting of quantum state discrimination, in which a receiver decides between hypotheses carried by states that, in general, admit no certain answer \cite{helstrom1976,holevo1973}. The theory has mapped the attainable limits (minimum-error tests and their symmetry structure, unambiguous discrimination, and many-copy error rates \cite{fuchs1999,ivanovic1987,dieks1988,peres1988,jaeger1995,chefles1998,eldar2003,audenaert2007,chefles2000,barnett2009,bae2015}), working precisely where unconditional certainty is unavailable: a measurement that must answer on every trial is certain exactly when the states are orthogonal, and by Naimark's theorem any general measurement is a projective measurement on a larger space \cite{neumark1940,watrous2018}.

	A quantum classifier, however, is built from data rather than handed its hypotheses. Classical samples are encoded into quantum states, weights and labels enter the preparation, and one circuit (constructed or trained once) must be applied to every test instance \cite{biamonte2017,carleo2019,dunjko2018}. Work on quantum classifiers has produced a variety of such circuits: encoding circuits \cite{schuld2019,havlicek2019}, interference circuits \cite{schuld2017}, data re-uploading \cite{perez2020}, and near-term variational circuits whose optimization and measurement demands are well studied \cite{cerezo2021,farhi2018,bharti2022}. Recent work has sharpened when quantum-mechanical data, or a quantum memory, extends what can be inferred from an experiment \cite{huang2022,huang2021,aaronson2007,arunachalam2017,huang2020}, variational constructions approach the optimal measurement of given states from above \cite{lee2024,useche2025}, and the intermediate regime in which the hypotheses are learned from finitely many training copies has been quantified for coherent-state classes \cite{zoratti2021}. What this literature leaves implicit is the physical content of a single decision: which elements of the input---the states, the encoding, and the auxiliary degrees of freedom that accompany a sample---fix the attainable error of one measurement, and what each element contributes. The question is not only academic: quantum-enabled receivers for optical communication already operate in this one-shot regime with trained short-depth circuits \cite{crossman2024}, and what such receivers can achieve in one shot (and what they can never exceed) is fixed by the layer developed here.

	A recent work \cite{recio2025} develops a single-shot framework for quantum classifiers: it defines when a classifier is near-deterministic---returning the same label on nearly every execution---bounds it through a reduction to multi-hypothesis testing on the embedded states, and derives a depth requirement on the embedding circuit. Both rest on the same foundation---a classification error is a discrimination error---but we ask about the input rather than the classifier: instead of bounding the self-consistency of a classifier's own labeling, we compute the true-label error of one test shot exactly, against the optimum of the declared input.

	Two elementary facts fix the optimum of a declared input, and they pull in opposite directions. First, distinguishability cannot be increased: quantum channels contract the trace distance, so the error of any discrimination task is bounded below by the geometry of the states as they are presented \cite{helstrom1976}. Certainty in one shot is therefore an orthogonality statement in the support sense---the criterion familiar from zero-error communication \cite{shannon1956}---and it carries over to quantum channels unchanged \cite{cubitt2011,duan2013,duan2016}. Second, geometry is not information: the same state admits different preparations \cite{hjw1993}, and what a state carries may reside in auxiliary systems correlated with it. Together, the two facts are why the input must be declared: geometry sets the floor, but what the state actually tells us is set by what accompanies it. Any sharp claim about classification must therefore specify what accompanies each state and make the correlations explicit.

	This paper develops a one-shot theory of classification rooted in state discrimination, and answers three questions. (i) When can a single measurement decide with certainty---for arbitrary encodings, arbitrary class sizes, and arbitrary auxiliary systems? (ii) When certainty is out of reach, what is the exact optimal error, expressed in closed form through quantities carried by the input itself? (iii) How is that optimum realized---by which circuit, which readout, at what register and preparation cost---and how can it be certified? The answers take the form of exact laws, an explicit construction, and a certification procedure.

	A deterministic one-shot classifier exists if and only if every opposite-class pair has orthogonal supports, and the criterion is realization-independent: any circuit, ancillas, or adaptive protocol induces a POVM on the input and cannot evade it (Proposition~1). Repetition does not evade it either: the minimal error follows the exact Helstrom law in powers of the pair overlap, the zero-error point remains isolated at every finite copy number, and the copy budget for a target error is a closed-form logarithm, governed asymptotically by the quantum Chernoff exponent (Theorem~2). So we found certainty can be restored by a record---a physical register that accompanies the input and carries the state's identity: certainty is attainable exactly when every conflicting pair---Call two opposite-class members a conflicting pair when their sample states overlap---carries distinguishable record states. The purification (purifying a mixed state) of the dataset exhibits this record explicitly, and in the minimal instance one record qubit is necessary and sufficient (Theorem~3). When the record's resolution is incomplete, the error remains exact: with readable records, the optimal error splits blockwise, one block per record value; refining the records can never increase it; and two elementary models---erasure and overlap of the record states---are between certainty and the uninformed guess (Theorem~4). Beneath every protocol lies a lower bound set by the label information the input carries (Theorem~5). Applied to the Deutsch--Jozsa problem, the same framework accounts for the one-shot advantage and places its origin in coherence: one coherent query resolves the two classes exactly, while no protocol commuting with the dephasing resolves them at all. This is consistent with the	empirical pattern that quantum advantages have so far been demonstrated on quantum data \cite{huang2020,huang2021,huang2022}.

	Since the above boundary is exact, two further results make the laws testable and locate their limits. The first turns the reporting rule into a certification with finite-sample guarantees. Finitely many calibration copies bracket the declared bound in a two-sided certificate; and a measured error below the input's own bound signals an undeclared channel rather than a stronger circuit. Such a witness detects a leak of relative weight $\lambda$ with controlled error probabilities from $n=\Theta(\lambda^{-2}\varepsilon^{-1})$ scored outcomes, a scaling we prove optimal (Theorem~6). The second result quantifies what the readout itself loses, and finds its blind spot. Being block diagonal in the record basis, the readout loses exactly a dephasing gap $g$ on coherent inputs, with a closed form for pure inputs (Sec.~\ref{sec:dephasing-gap}). When dephasing erases the difference between the classes entirely, committed protocols---those commuting with the record-basis dephasing, classical direct readout being the extreme case---stay at the uninformed guess at every sample size, while one joint measurement decides with certainty; the extremal pairs are exactly characterized (Theorem~7).

	On this basis we give the corresponding architecture: a record-controlled unitary operator whose three-level readout either returns the label or withholds it, together with attribution rules that say where the resolution physically resides---what the source wrote into the state and what the record carries. Every exact value is checked numerically. The checks use synthetic ensembles, and no simplification is involved: every law depends only on invariants---overlaps, priors, the record Gram matrix---so such an ensemble directly realizes the theoretical object. The readout circuit itself is run on a simulator for three- and four-record instances, and it compiles along its own architecture into sixty-two elementary gates that reproduce the target measurement to machine precision.

\begin{figure*}[t]
		\centering
		\begin{minipage}[t]{0.46\textwidth}
			\raggedright
			(a)\\[1pt]
			\includegraphics[width=\linewidth]{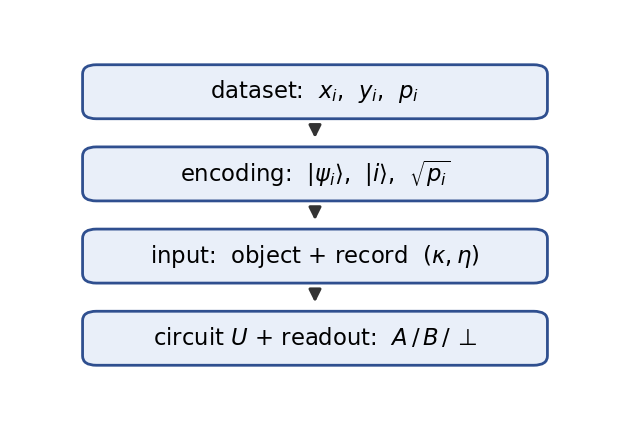}
		\end{minipage}\hfill
		\begin{minipage}[t]{0.52\textwidth}
			\raggedright
			(b)\\[1pt]
			\includegraphics[width=\linewidth]{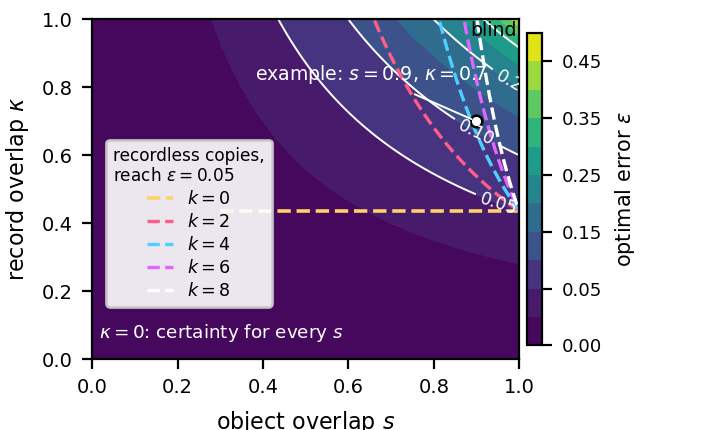}
		\end{minipage}
		\caption{The one-shot laws at a glance. (a) A dataset is encoded once (samples into states, members into record states, weights into amplitudes) and every test instance presents one object together with the record it carries; a single circuit ends in a readout that returns the label or withholds it. (b) Decision diagram of the input (equal priors): color gives the optimal error $\varepsilon=\frac{1}{2}(1-\sqrt{1-s^{2}\kappa^{2}})$ as a function of the object overlap $s$ and the record overlap $\kappa$; the edge $\kappa=0$ is certainty for every $s$, the corner $s=\kappa=1$ is the blind value; dashed curves are the equal-error frontier for $\varepsilon=0.05$ at $k=0,2,4,6,8$ recordless copies, $\kappa=\sqrt{4\varepsilon(1-\varepsilon)}/s^{k}$ (Secs.~\ref{sec:arch} and \ref{sec:cert}).}
		\label{fig:overview}
	\end{figure*}

	The paper is organized as follows. Sections II--V develop the one-shot limit, copies and the isolation of zero error, the record criterion with the dephasing gap of the readout, and the exact resolution bound with its elementary models; Section VI follows a dataset through the protocol; Sections VII and VIII verify the exact values numerically and turn the below-bound rule into a finite-sample certification; Section IX discusses placement and open questions. Appendices A--C collect the proofs, Figure~\ref{fig:overview} gives the input and its decision diagram at a glance, and a companion paper develops the complete theory of readout coherence.

	\section{The one-shot limit of quantum classifiers}\label{sec:oneshot-limit}
	
	We begin with the one-shot regime: a decision must be made from a single copy of the encoded input. Such a quantum classifier is realized by a unitary operator $U$ acting on the joint space $\mathcal{H}_d\otimes\mathcal{H}_c$, where $\mathcal{H}_d$ denotes the Hilbert space of the encoded data and $\mathcal{H}_c$ is a two-dimensional ancillary (classifier) register. The ideal classifier is defined by the simultaneous mappings
	\begin{equation}\label{eq:1}
		U\bigl(|\psi_i\rangle\otimes|0\rangle\bigr)=|\varphi_i\rangle\otimes|0\rangle_A,
		\qquad i\in\{1,\dots,n_A\},
	\end{equation}
	\begin{equation}\label{eq:2}
		U\bigl(|\psi_j\rangle\otimes|0\rangle\bigr)=|\varphi_j\rangle\otimes|1\rangle_B,
		\qquad j\in\{1,\dots,n_B\},
	\end{equation}
	where:
	$|\psi_i\rangle,|\psi_j\rangle\in\mathcal{H}_d$ are the normalized states into which the classical samples $a_i$ (class $A$) and $a_j$ (class $B$) are bijectively encoded;
	$|0\rangle\in\mathcal{H}_c$ is the common initial state of the ancillary qubit, in which every input is presented to the circuit; $U$ is the ideal quantum classification circuit, a unitary on $\mathcal{H}_d\otimes\mathcal{H}_c$, and the two mappings are required to hold simultaneously for all members of both classes; $|\varphi_i\rangle,|\varphi_j\rangle\in\mathcal{H}_d$ are the by-product states left in the data register, whose values are otherwise unconstrained---unitarity only preserves their normalization; and $|0\rangle_A,|1\rangle_B\in\mathcal{H}_c$ are the mutually orthogonal label states of the ancilla that label the two classes, $\langle 0|1\rangle=0$. Here the label $|0\rangle_A$ is the same computational-basis state as the initial $|0\rangle$; the subscript recalls its role as the class-$A$ label, and similarly for $|1\rangle_B$. The resulting decision rule is: after the evolution, a projective measurement of the ancilla in the computational basis yields $|0\rangle_A$ (label $A$) with probability one for every class-$A$ input, and $|1\rangle_B$ (label $B$) with probability one for every class-$B$ input. 

	The classifier is a single process, fixed before the input arrives, so it can rule out no input state in advance. That very predictability is what permits label injection: the input carries the desired label---in the sample itself, or in degrees of freedom the declared input leaves unspecified---and the classifier reports it without discriminating the states. Everything therefore turns on what a fixed process can preserve. General channels are contractive for the trace distance $D(\rho,\sigma)=\tfrac12\|\rho-\sigma\|_1$, $D\bigl(\mathcal{E}(\rho),\mathcal{E}(\sigma)\bigr)\le D(\rho,\sigma)$ (a data-processing inequality), with equality exactly for isometric---in particular unitary---evolution. Distinguishability is therefore fixed by the encoding and cannot be increased by the circuit. Both directions of the equivalence now follow: If the two encoded states are not support-orthogonal, $D<1$; processing cannot increase $D$, and no measurement can distinguish states with $D<1$ with certainty---the Helstrom bound gives $p_{\mathrm{err}}\ge\tfrac12(1-D)$ for equal priors. Ancillas, mid-circuit measurements and adaptive feed-forward change nothing, since any such procedure reduces to a generalized measurement (POVM) on the input. Conversely, if the encoded states have orthogonal supports, projecting onto the two class subspaces classifies them with certainty. Certainty is equivalent to orthogonality, and orthogonality is a property of the encoding alone.

	\subsection{The ideal quantum classifier and its obstruction}
	
	Consider the two encoded states $|\psi_1\rangle,|\psi_2\rangle$ and the ideal mapping above. Unitarity preserves inner products. Taking the inner product of the left- and right-hand sides of Eqs.~\eqref{eq:1} and \eqref{eq:2} gives
	\begin{equation}\label{eq:3}
		\langle 0|\langle\psi_1| U^\dagger U |\psi_2\rangle |0 \rangle =\langle \varphi_1| \varphi_2\rangle\, \langle 0|1\rangle = 0 ,	
	\end{equation}
	so a necessary condition for the ideal quantum classifier is that the two encoded states be orthogonal. The by-products $|\varphi_i\rangle$ are irrelevant and orthogonality of the ancilla label states alone forces the input overlap to vanish.
	
	The same conclusion can be stated without reference to any particular circuit decomposition: taken as a whole, the circuit together with the final measurement realizes a two-outcome POVM $\{E_A,E_B\}$, $E_A+E_B=I$, acting on the input. Perfect classification demands
	
	\begin{equation}\label{eq:4}
		\langle\psi_1|E_A|\psi_1\rangle=1,\qquad \langle\psi_2|E_B|\psi_2\rangle=1 .
	\end{equation}
	
	Since $0\le E_A\le I$, the first equality forces $E_A|\psi_1\rangle=|\psi_1\rangle$; since $E_B=I-E_A$, the second forces $E_A|\psi_2\rangle=0$. Hermiticity of $E_A$ then yields
	\begin{equation}
		\langle\psi_1|\psi_2\rangle	=\langle E_A\psi_1|\psi_2\rangle =\langle\psi_1|E_A\psi_2\rangle =0 ,
	\end{equation}
	reproducing Eq.~\eqref{eq:3}. So, every physical realization of a quantum classifier---any circuit depth, any ancilla state or dimension, any intermediate measurement with classical	feed-forward---amounts to a POVM on the input. No architectural choice can evade the condition. We call this reduction (the equivalence of every protocol to a POVM on the input) the \emph{normal form}.
	
	\begin{figure} 
		\centering
		\includegraphics[width=0.7\linewidth]{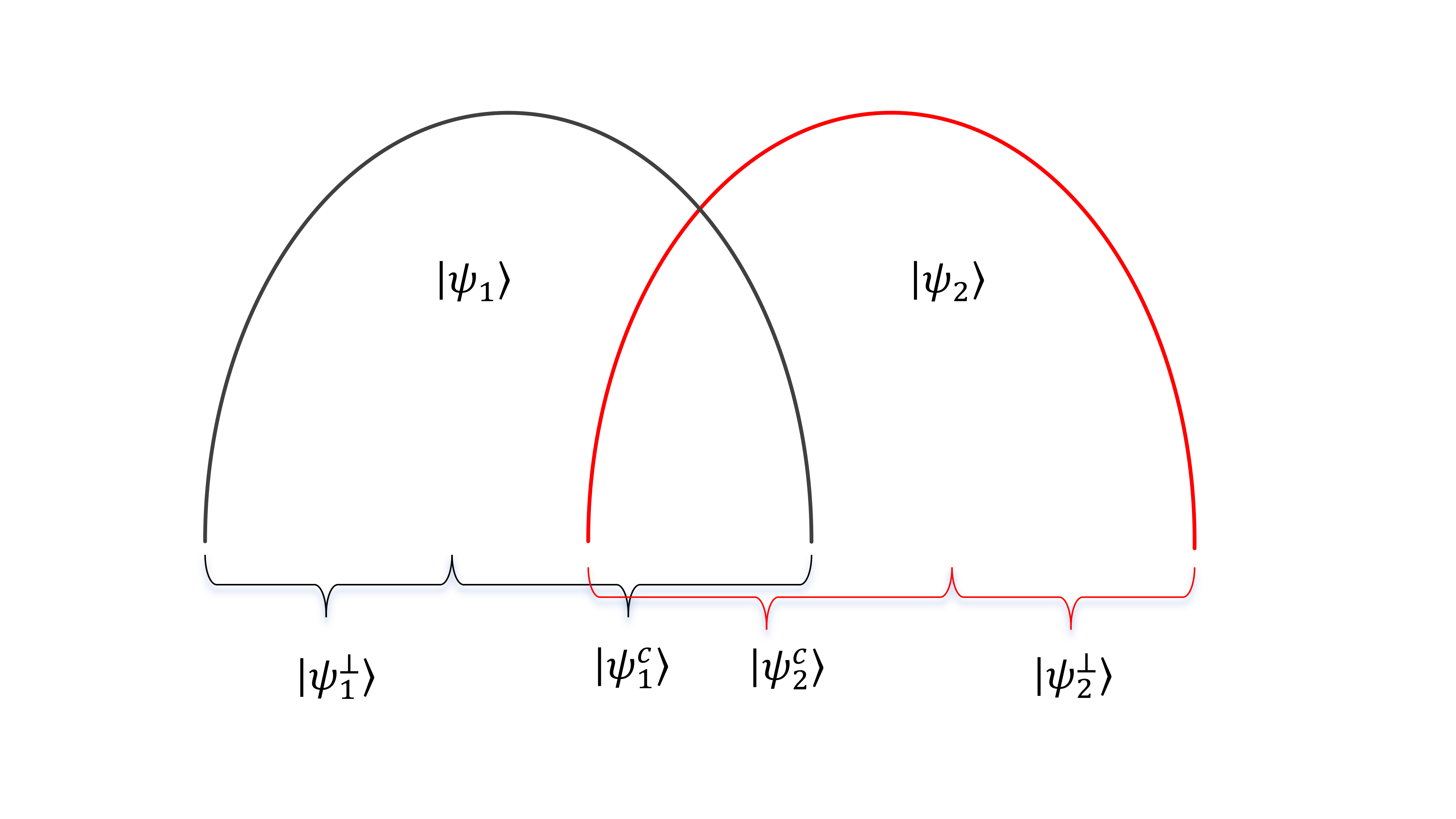}
		\caption{Decomposition of the encoded states into a component orthogonal to the other state, $|\psi_i^{\perp}\rangle$ (weight $p_i$), and a common component, $|\psi_i^{c}\rangle$ (weight $q_i$). The overlap $\langle\psi_1|\psi_2\rangle=\sqrt{q_1q_2}\,S_{12}$ is carried entirely by the common components; an ideal classifier exists if and only if $q_1q_2=0$.}
		\label{fig:1}
	\end{figure}
	
	Inserting the decomposition displayed in Fig.~\ref{fig:1}, $|\psi_i\rangle =\sqrt{p_i}\, |\psi_i^{\perp}\rangle + \sqrt{q_i}\,|\psi_i^{c}\rangle$, makes the obstruction explicit. The coefficients may be taken real without loss of generality, because any phases they carry can be absorbed into	the definitions of $|\psi_i^{\perp}\rangle$ and $|\psi_i^{c}\rangle$, each of which enters the decomposition of a single state only. The phase of the overlap is thereby concentrated entirely in
	$S_{12}=\langle\psi_1^{c}|\psi_2^{c}\rangle$, and only $|S_{12}|$ enters what follows:
	\begin{equation}	\label{eq:6}
		\langle\psi_1|\psi_2\rangle	=\sqrt{q_1q_2}\,\langle\psi_1^{c}|\psi_2^{c}\rangle 	=\sqrt{q_1q_2}\,S_{12},
	\end{equation}
	Here, $|S_{12}|\le1$. This bound is saturated by the optimal decomposition, in which the common components are parallel: $|\psi_2^{c}\rangle=e^{i\varphi}|\psi_1^{c}\rangle$. Consequently, $S_{12}=e^{i\varphi}$. In that decomposition, the entire overlap comes from the common parts. Therefore, $|\langle\psi_1|\psi_2\rangle|^2=q_1q_2$. The states are orthogonal if and only if at most one of them has weight on the common subspace. Hence, the ideal classifier exists if and only if $q_1q_2=0$. That is, the two states must share no common component. Any nonzero overlap renders Eqs.~\eqref{eq:1} and \eqref{eq:2} unsolvable. Equivalently, this occurs when $|\langle\psi_1|\psi_2\rangle|^{2}=q_1q_2\,|S_{12}|^{2}>0$, which is a decomposition-independent quantity. In this case, the attainable performance is governed by minimum-error state discrimination.
	
	\subsection{The general criterion}
	
	The above is the simplest instance of a statement that holds for arbitrary encodings. Let the two classes be encoded into ensembles of (possibly mixed) states $\mathcal E_A=\{(p_i,\rho_i)\}$, $\mathcal E_B=\{(q_j,\sigma_j)\}$ on a common Hilbert space $\mathcal H$, with $\sum_ip_i=\sum_jq_j=1$. Write $\supp\rho=(\ker\rho)^{\perp} = \mathrm{ran}\,\rho$ for the support of a state and let $V_A = \mathrm{span} \bigcup_i \supp\rho_i$, $V_B=\mathrm{span}\bigcup_j\supp\sigma_j$ be the class subspaces.
	
	\medskip
	\noindent Proposition 1 (one-shot limit).--- A deterministic one-shot quantum classifier exists if and only if every class-$A$ state is support-orthogonal to every class-$B$ state,
	\begin{equation}\label{eq:7}
		\supp\rho_i\,\perp\,\supp\sigma_j\quad\forall\,i,j	\qquad\Longleftrightarrow\qquad V_A\,\perp\,V_B .
	\end{equation}
	The criterion refers to the states as encoded. Whether a deterministic one-shot classifier exists is a property of the encoding alone. The criterion itself is the support-orthogonality condition of perfect state discrimination, a standard fact; we record it as a proposition because every subsequent result---the copy budget, the record criterion, the certification---refers to it in this classifier form.
	\medskip
	
	The proposition rests on two elementary facts: processing cannot sharpen, and certainty is an orthogonality statement.
	
	(i) Processing cannot sharpen. Any quantum classifier is a quantum channel $\Lambda$ applied to the input, followed by a two-outcome measurement. Uhlmann's fidelity is monotone under channels,
	\begin{equation}\label{eq:8}
		\Fid(\Lambda\rho,\Lambda\sigma)\;\ge\;\Fid(\rho,\sigma),
	\end{equation}
	with $\Fid(\rho,\sigma)=\|\sqrt\rho\sqrt\sigma\|_1^2$ (for pure states $\Fid =|\langle\psi | \phi\rangle|^2 $); correspondingly, the trace distance (the operational measure of distinguishability) cannot	increase. The overlap of the two classes is monotone non-decreasing under processing; no circuit makes the encoded states more distinguishable.
	
	(ii) Certainty is an orthogonality statement. Let the final	measurement be the POVM $\{M_A,M_B\}$, $M_A+M_B=I$. Success with probability one means $\Tr(M_A\rho_i)=1$ and $\Tr(M_B\sigma_j)=1$ for all
	$i,j$. Since $0\le M_A\le I$, this forces $M_A$ to act as the identity on each $\supp\rho_i$ and as zero on each $\supp\sigma_j$. Hermiticity of	$M_A$ then gives, for $v\in\supp\rho_i$, $w\in\supp\sigma_j$,
	\begin{equation}
		\langle v|w\rangle =\langle M_Av|w\rangle = \langle v|M_Aw\rangle = 0,
	\end{equation}
	which is precisely \eqref{eq:7}. A decision operator that is certain on both classes admits no direction common to the two.
	
	Sufficiency is equally explicit. $V_A$ and $V_B$ are the subspaces spanned by the supports of the class-$A$ and class-$B$ states, and let $\Pi_{V}\;\bigl(\,\text{equivalently }\Pi_{V_A},\ \Pi_{V_B}\,\bigr)$ denote the orthogonal projector onto the subspace $V$; it is characterized by
	\begin{equation}
		\Pi_{V}\,\bigl|\phi\bigr\rangle=
		\begin{cases}
			|\phi\rangle, & |\phi\rangle\in V,\\[2pt]
			0, & |\phi\rangle\in V^{\perp}.
		\end{cases}
	\end{equation}
	Assume $V_A\perp V_B$ and consider the two-outcome projective measurement with elements
	\begin{equation}
		M_A=\Pi_{V_A},
		\qquad
		M_B=I-\Pi_{V_A}=\Pi_{V_A^{\perp}} ,
	\end{equation}
	which satisfy $M_A+M_B=I$, $M_A,M_B\succeq0$ and $M_AM_B=0$. Therefore, they form a valid POVM. For every class-$A$ state, $\supp\rho_i\subseteq V_A$ implies $M_A\rho_i=\rho_i$. Hence, $\Tr[M_A\rho_i]=1$. For every class-$B$ state, $\supp\sigma_j\subseteq V_B\subseteq V_A^{\perp}$ implies $M_A\sigma_j=0$. Hence, $\Tr[M_B\sigma_j]=1$. The measurement therefore classifies every member of both ensembles with probability one. 
	
	When the two class subspaces span the whole space, $V_A\oplus V_B=\mathcal{H}$, one may equally write $M_B=\Pi_{V_B}$. In general, the correct second element is the complement projector $I-\Pi_{V_A}$, which acts as the identity on all of $V_A^{\perp}$. Any residual subspace orthogonal to both $V_A$ and $V_B$ is assigned to outcome $B$; in the three-level readout of Sec.~\ref{sec:purification} the same residual is withheld as $\bot$.

	\subsection{Consequences of the criterion}
	(a) Enlarging the ancilla does not help. In the fixed-ancilla model of	Eqs.~\eqref{eq:1} and \eqref{eq:2}, no unitary---acting on the system together with any number of ancillas prepared in any fixed state---followed by	any measurement can classify overlapping states with certainty.	Enlarging the ancilla, deepening the circuit and adding measurement rounds cannot help; by \eqref{eq:8}, the failure is invariant under all preprocessing. Only orthogonality of the encoded states, or auxiliary systems correlated with the label (see (d)), can restore certainty.
	
	(b) The optimal error. By Proposition 1 the attainable performance is governed by minimum-error discrimination. For class priors $\pi_A+\pi_B=1$ and class averages	$\varrho_A =\sum_ip_i \rho_i$, $\varrho_B=\sum_jq_j\sigma_j$, the error of any classifier satisfies
	\begin{equation}\label{eq:12}
		p_{\mathrm e}\;\ge\; \frac{1}{2}\Bigl(1-\bigl\|\pi_A\varrho_A-\pi_B\varrho_B\bigr\|_1\Bigr),
	\end{equation}
	with equality for the Helstrom measurement. For pure states, writing the prior-weighted weights as $\alpha_i=\pi_Ap_i$ and $\beta_j=\pi_Bq_j$, for every pair of instances
	\begin{equation}\label{eq:13}
		p_{\mathrm{e}}\;\ge\;\max_{i,j}\;\frac{1}{2}\Bigl[(\alpha_i+\beta_j)
		-\bigl\|\alpha_i\rho_i-\beta_j\sigma_j\bigr\|_1\Bigr].
	\end{equation}
	For pure $\rho_i,\sigma_j$ the norm evaluates to $\sqrt{(\alpha_i-\beta_j)^2+4\alpha_i\beta_j(1-F_{ij})}$ with $F_{ij}$ the squared fidelity and it reduces to $\frac12(1-\sqrt{1-s^2})$ for equal priors and one pair with overlap $s^2=\Tr(\rho_i\sigma_j)$. Each term is the optimal error of one cross-class pair with weights $\alpha_i,\beta_j$, hence a lower bound for the full problem (additive pairwise lower bounds for multi-state discrimination are given in Ref.~\cite{montanaro2008}); the bound need not be tight, since the pair ignores the remaining members, while for two-member classes the maximum coincides with the Helstrom error of Eq.~\eqref{eq:12}.
	
	(c) The zero-error point is isolated. Certainty is attainable only on the orthogonal side of \eqref{eq:7}; any nonzero overlap leaves a strictly positive error at every finite copy number (Sec.~\ref{sec:copies}).
	
	(d) Label injection. The limit above concerns label-blind protocols, in which auxiliary registers are prepared independently of the class. If the preparation may depend on the label, certainty becomes trivial---for binary classes, a single qubit in $|0\rangle_A$ ($|1\rangle_A$) for class $A$ ($B$) makes all cross-class states orthogonal. Any claim of perfect classification must therefore either specify a label-blind protocol or be accompanied by a declaration of the label information concealed in the auxiliaries.
	
	(e) Distributional classes. The same criterion applies when the classes are distributions over $\mathcal S(\mathcal H)$ with support sets $S_A,S_B$: certainty for every pair of members requires $\mathrm{span}\bigcup_{\rho\in S_A}\supp\rho\perp \mathrm{span}\bigcup_{\sigma\in S_B}\supp\sigma$; overlapping class distributions can never be classified deterministically.
	\section{The cost of certainty: the isolation of zero error and copies}\label{sec:copies}
	
	The previous section leaves a sharp alternative. If the opposite-class states have orthogonal supports---or the sample carries auxiliaries correlated with the label---one shot suffices for certainty; otherwise every fixed number of copies leaves a strictly positive error, bounded below by \eqref{eq:12}. At any fixed sample size the achievable error is thus either $0$ or a zero-error gap. A definite one-shot answer is impossible whenever the two classes overlap in Hilbert space. The usual approach in a statistical experiment is copies. With $k$ copies of the sample available, the optimal	error decays exponentially in $k$ and remains strictly positive at every finite $k$.
	
	\medskip
	\noindent\textbf{Theorem 2 (copies cannot restore certainty).}
	Consider two equally likely encodings.
	\begin{itemize}
		\item[(i)] (Pure states, closed form.) For $|\psi\rangle,|\phi\rangle$ with overlap $s=|\langle\psi|\phi\rangle|$, the minimal error over all measurements on $k$ copies is
		\begin{equation}
			p_k=\frac{1}{2}\Bigl(1-\sqrt{1-s^{2k}}\Bigr),
			\label{eq:14}
		\end{equation}
		attained by the Helstrom measurement on $|\psi\rangle^{\otimes k}$ versus $|\phi\rangle^{\otimes k}$. The exact copy cost required to reach a target error $\varepsilon<\tfrac12$ is
		\begin{equation}
			k^\ast(\varepsilon)
			=\frac{\ln\!\bigl[4\,\varepsilon(1-\varepsilon)\bigr]}{2\ln s}
			\qquad(\text{rounded up}).
			\label{eq:15}
		\end{equation}
		\item[(ii)] (General states.) For arbitrary states $\rho,\sigma$ the error decays as $p_k=e^{-k\xi+o(k)}$, with the quantum Chernoff exponent
		\begin{equation}\label{eq:16}
			\xi=-\ln\min_{0\le t\le1}\Tr\!\left[\rho^{t}\sigma^{1-t}\right]
		\end{equation}
		For every finite $k$, the error is strictly positive unless the single-copy supports are orthogonal.
	\end{itemize}
	\noindent The complete proof is collected in Appendix~\ref{app:copies}:	Step~1 fixes the benchmark, Steps~2--3 establish the closed form and its inversion, Step~4 gives the general-state rate, and Step~5 proves the isolation of certainty.
	\medskip
	
	By the normal form of the previous section, any protocol acting on the $k$ copies---whether adaptive or not, and regardless of intermediate measurements or classical feed-forward---is equivalent to a two-outcome POVM on the pair $\rho^{\otimes k},\sigma^{\otimes k}$. The optimal error is therefore the Helstrom error of this pair. The $k$-copy joint state raises the overlap to the $k$-th power. Fidelity multiplies: $F_k=F(\rho^{\otimes k},\sigma^{\otimes k})=F(\rho,\sigma)^k$. For pure states, $F=s^2$. The Helstrom error for two pure states depends only on fidelity: $p=\tfrac12 (1-\sqrt{1-F} )$. Substituting $F=s^{2k}$ yields Eq.~\eqref{eq:14}. In information-theoretic terms, the decay of the error is governed by the per-copy Chernoff quantity $\xi=2\ln(1/s)$; the error exponent accumulates linearly with the number of copies. Eq.~\eqref{eq:15} gives the exact number of copies required for a target confidence.
	
\begin{figure}[t]
		\includegraphics[width=\columnwidth]{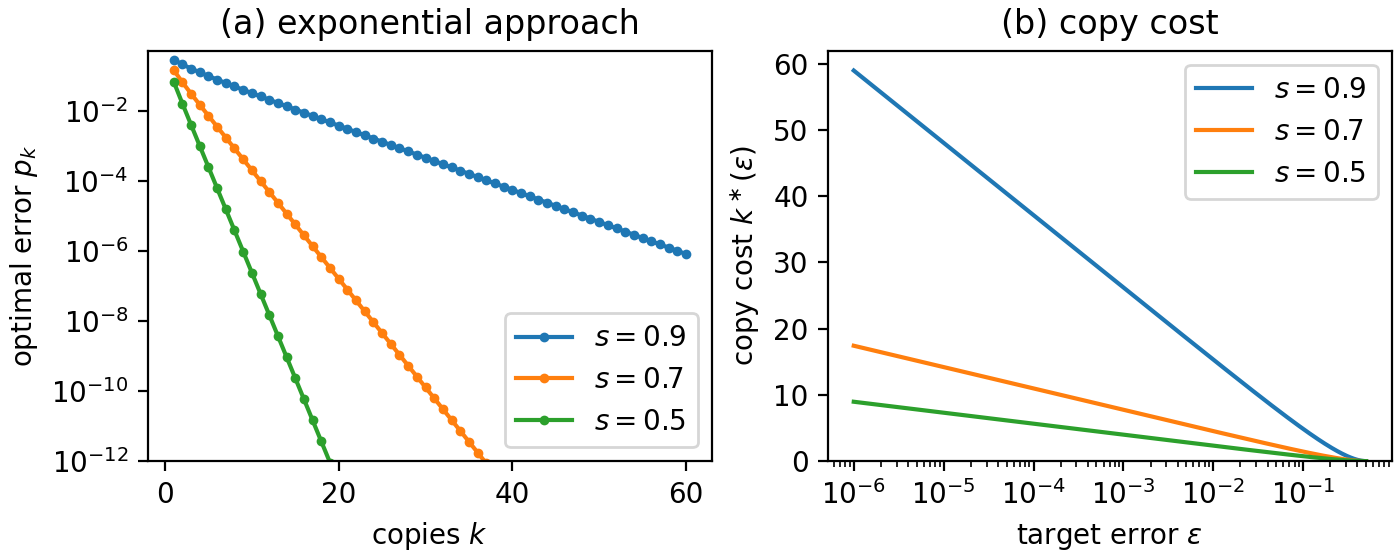}
		\caption{(a) Optimal error $p_k$ [Eq.~\eqref{eq:14}] versus the number of copies $k$ for overlaps $s=0.9,\,0.7,\,0.5$. (b) Exact copy budget $k^\ast(\varepsilon)$ [Eq.~\eqref{eq:15}] versus target error $\varepsilon$; straight lines reflect $k^\ast\propto\ln(1/\varepsilon)$.}
		\label{fig:copies}
	\end{figure}

	Copying is a statistical resource: it drives the error to zero only in the limit, whereas certainty is a geometric property of supports, unaffected by copying. Since $\supp(\rho^{\otimes k})=(\supp\rho)^{\otimes k}$ and $\Tr[\rho^{\otimes k}\sigma^{\otimes k}]=(\Tr\rho\sigma)^k$, perfect distinguishability with $k$ copies holds if and only if it holds with one copy. Consequently, for non-orthogonal supports, $\sup_k p_{\rm succ}=1$, but this value is never attained at any finite $k$. Therefore, the zero of the error axis is \emph{isolated} (Appendix~\ref{app:copies}, Step 5). Figure~\ref{fig:copies} illustrates (a) the exponential approach and (b) the copy budget \eqref{eq:15}. The straight lines in (b) indicate $k^\ast\propto\ln(1/\varepsilon)$.
	
	At $k=1$, Eq.~\eqref{eq:14} reduces to the Helstrom bound from the previous section. The mixed-state rate (ii) (Eq.~\eqref{eq:16}) shows that the exponential decay rate of the error is characterized by the Chernoff information per-copy. Since this information depends on the geometric overlap of the states, the overlap structure directly dictates the quantitative relation between the number of copies and confidence. Overcoming this limitation requires changing the encoding. This is the subject of the following section.
	
	\section{Orthogonalization by purification}\label{sec:purification}
	
	The two preceding sections delimit what a quantum classifier can do: a deterministic one-shot decision requires the encoded states of the two classes to have orthogonal supports (Proposition~1), and no number of copies can create that orthogonality (Theorem~2). When the encoded states overlap, orthogonality cannot be extracted from the sample; it must be carried with the sample, in the form of a record that holds its classical identity. The remainder of this section constructs such a record and derives its consequences.
	
	A classical dataset consists of samples $x_i$ ($i=1,\dots,N$), class labels $y_i\in\{A,B\}$, and weights $p_i$. This dataset enters the quantum construction through a set of fixed maps.
	
	Specifically, samples are mapped to quantum states: $x_i\mapsto|\psi_i\rangle\equiv|\psi(x_i)\rangle$, by any fixed embedding (e.g.\ amplitude or angle encoding). Sample identities are mapped to register states: $i\mapsto|i\rangle$. Where a label register is used, labels are mapped to label states: $y_i\mapsto|y_i\rangle$. Weights are mapped to amplitudes: $p_i\mapsto\sqrt{p_i}$.
	
	All subsequent derivations depend only on the encoded data---the states $|\psi_i\rangle$ and $|\sigma_j\rangle$, their overlaps $\langle\psi_i|\sigma_j\rangle$, and the orthogonality of the register states. The choice of encoding is part of the dataset, not part of the classifier.
	
	The core difficulty arises from the non-orthogonality of the encoded states themselves. Two encoded states $|\psi_i\rangle$ and $|\sigma_j\rangle$ can overlap arbitrarily, which is an intrinsic property of quantum states.
	
	To resolve this, we introduce a \emph{record register} (different from data labels). Unlike encoded states, records of distinct samples are inherently different. By construction, distinct records $i \neq j$ are mapped to orthogonal register states $|i\rangle$ and $|j\rangle$, satisfying $\langle i|j\rangle=0$. This asymmetry (data states can overlap, but records are constructed orthogonal) forms the basis of all subsequent derivations.
	
	This logic is summarized in a single inner product:
	\begin{equation}
		\bigl(\langle\psi_i|\otimes\langle i|\bigr)	\bigl(|\sigma_j\rangle\otimes|j\rangle\bigr)
		=\langle\psi_i|\sigma_j\rangle\,\delta_{ij}.
		\label{eq:17}
	\end{equation}
	
	Here, the record inner product $\delta_{ij}$ plays the decisive role. As long as $i \neq j$, regardless of the magnitude of the data inner product $\langle\psi_i|\sigma_j\rangle$, the joint inner product strictly vanishes due to the orthogonality of the records ($\delta_{ij}=0$). Consequently, if the data states happen to be orthogonal, no records are needed; for every other overlapping pair, the records provide the necessary orthogonal separation.
	
	In purification language, by entangling the overlapping data with an orthogonal reference system (the record register), one constructs a pure state in a larger Hilbert space. Specifically, the encoder purifies the mixed data. A member known to be the $i$th sample is encoded as the pure state $|\Psi_i\rangle=|\psi_i\rangle_S\otimes|i\rangle_R$ (a mixed member as $\rho_i\otimes|i\rangle\langle i|$) so that each class becomes the canonical purification of its ensemble,
	\begin{equation}
		\begin{split}
			|\Psi_A\rangle&=\sum_{i\in A}\sqrt{p_i}\,
			|\psi_i\rangle_S\otimes|i\rangle_R,\\
			|\Psi_B\rangle&=\sum_{j\in B}\sqrt{q_j}\,
			|\sigma_j\rangle_S\otimes|j\rangle_R .
		\end{split}
		\label{eq:18}
	\end{equation}
	
	The register carries the identity of each branch, and reading it returns the sample record with probability $p_i$. (Mixed data is data whose register was discarded; purification retains it.) For disjoint record sets, Eqs.~\eqref{eq:17} and \eqref{eq:18} give
	\begin{equation}
		\langle\Psi_A|\Psi_B\rangle
		=\sum_{i\in A}\sum_{j\in B}\sqrt{p_iq_j}\,
		\langle\psi_i|\sigma_j\rangle\,\delta_{ij}=0 ,
		\label{eq:19}
	\end{equation}
	whatever the states do: the classes are orthogonal, and the distinguishability of the inputs now rests on the records rather than on the states. All class-$A$ inputs live in the span of $\{ |\psi_i\rangle|i\rangle\}_{i\in A}$, all class-$B$ inputs in its orthogonal complement: the decision is a single projective measurement, in one shot.
	
	This construction merges state preparation into a single operation. A per-sample scheme prepares members one at a time and resets the apparatus between them. In contrast, the purified states \eqref{eq:18} are prepared in a single coherent run.
	
	Specifically, initialize the record register in $\sum_i\sqrt{p_i}\,|i\rangle_R$. Hold the data system in a fixed fiducial state $|0\rangle_S$. Apply one multiplexed unitary,
	\begin{equation}
		U=\sum_i|i\rangle\langle i|_R\otimes V_i ,
		\qquad V_i|0\rangle_S=|\psi_i\rangle_S .
		\label{eq:20}
	\end{equation}
	
	A single operation writes the entire dataset (every member, with its weight) into one pure state. The states $|i\rangle_R$ can be any orthonormal family, such as the computational basis of the register. Only their orthogonality $\langle i|j\rangle=\delta_{ij}$ is used.
	
	Consequently, the number of mid-circuit resets is also reduced to one. The physical overhead is explicit: a record register of $\lceil\log_2(N+1)\rceil$ qubits (one value reserved for an input that carries no record, the \emph{empty tag}) and multiplexed controls for the $V_i$. This approach eliminates sequential repetition, but it does not reduce the circuit depth.
	
	In a per-sample scheme, the two central operations of a classifier (data preparation and restoration of distinguishability) are performed separately. Every member is prepared afresh, and the resolution of overlaps must be imported from elsewhere. In the purification construction, the same physical register performs both functions. Its states serve as the multiplexing control, allowing one circuit to hold the entire dataset coherently [Eq.~\eqref{eq:20}]. Meanwhile, its orthogonality $\langle i|j\rangle=\delta_{ij}$ is identical to the orthogonality that separates the classes in the joint space [Eqs.~\eqref{eq:17}--\eqref{eq:19}]. A single preparation removes the $N$-run preparation cost, and the same register supplies the orthogonality. When the register is imperfect, both functions degrade simultaneously. This coupling is quantified in the following section.
	
	The register must be physical. It is written at preparation (the device that samples the data knows which sample it emits) and it must be carried together with the sample. It cannot be generated at test time. If a record fails to differ across a conflicting pair, it does not constitute a valid record. Therefore, any claim of deterministic classification must explicitly exhibit the physical register that carries its resolution. The results below state the construction and its physical constraints in general form.

	\medskip
	\noindent\textbf{Lemma 1 (No record, no decision).}
	If every input is accompanied by an auxiliary prepared in a fixed state $\chi$, the reachable measurement statistics are equivalent to those of a POVM on the object alone. In particular, determinism remains impossible whenever the bare criterion of Proposition~1 fails.
	\medskip
	
	This follows from the reduction in the Appendix~\ref{app:crossing} (Step~1). Every protocol induces a measurement $\{F_m\}$ on the joint input. Tracing out the auxiliary yields an operator $O_m$ acting on the object alone,
	\begin{equation}
		\Tr[F_m(\rho\otimes\chi)]=\Tr[O_m\rho],\qquad
		O_m=\Tr_{\rm aux}[(I\otimes\chi)F_m],
		\label{eq:reduce}
	\end{equation}
	where $\{O_m\}$ forms a legitimate POVM on the object. Consequently, a fixed record register (including a uniform superposition) cannot increase distinguishability. It cannot impart orthogonality that the data does not possess.
	
	\medskip
	\noindent\textbf{Theorem 3 (Constructive orthogonalization).}
	Consider inputs of the form (object)$\otimes$(record), with classical records $k_i$.
	\begin{itemize}
	\item[(i)] (Criterion.)---Deterministic one-shot quantum classification is possible if and only if every conflicting pair (members of opposite classes with overlapping objects) carries distinct records. This criterion is expressed as
	\begin{equation}
		\supp\rho_i\,\perp\,\supp\sigma_j
		\qquad\text{or}\qquad k_i\neq k_j ,
		\label{eq:separate}
	\end{equation}
	equivalently, Proposition~1 applied to the input states $\rho_i\otimes|k_i\rangle\langle k_i|$.
	
	\item[(ii)] (Sufficiency.) Records are what make condition (i) attainable: they replace overlapping marginals by orthogonal block supports. Condition (i) states that, for each record value $k$, the class-$A$ and class-$B$ supports lie in mutually orthogonal regions, $W^A_k\perp W^B_k$. A single projective measurement on sample and register together therefore decides:
	\begin{equation}
		\Pi=\bigoplus_k\Pi_{W^A_k}\otimes|k\rangle\langle k|_R ,
		\label{eq:blockmeas}
	\end{equation}
	which returns the label with certainty. Since $\Pi$ is block diagonal in the record basis, reading the record first and then testing membership in the corresponding block yields the same statistics: block diagonal and record-controlled describe one and the same POVM. The purification construction of Eqs.~\eqref{eq:17}--\eqref{eq:18} is the case in which every sample carries its own record, declared as part of the input. In particular, a single carried qubit is necessary and sufficient---two labels require a two-dimensional record---(Lemma~1).
	
	\item[(iii)] (No-go.)---A conflicting pair with equal records cannot be distinguished. Its inputs still overlap in the joint space, and certainty is impossible by Proposition~1. If the two inputs agree in every degree of freedom (the same state in both ensembles) no scheme can distinguish them. This is the limiting case of the ensemble no-go.
	\end{itemize}
	\medskip
	
	The decision of Theorem~3(ii) is a single projective measurement, and it admits a compact circuit realization.
	
	The procedure is as follows. Attach a readout register---the three-level promotion of the two-dimensional ancillary register of Sec.~\ref{sec:oneshot-limit}---in $|0\rangle_l$. Apply a unitary controlled by the record,
	\begin{equation}
		U=\bigoplus_k U_k,\qquad U_k=P^A_k\otimes I_l+P^B_k\otimes W^{(1)}_l+P^{\perp}_k\otimes W^{(2)}_l ,
		\label{eq:readoutcircuit}
	\end{equation}
	where $P^A_k,P^B_k$ are the projectors onto the mutually orthogonal regions $W^A_k\perp W^B_k$, $P^{\perp}_k=I-P^A_k-P^B_k$ is the projector onto the remaining subspace, and $W^{(1)}_l$, $W^{(2)}_l$ are unitaries on the readout with $W^{(1)}_l|0\rangle_l=|1\rangle_l$, $W^{(2)}_l|0\rangle_l=|2\rangle_l$. Since the three projectors are mutually orthogonal and sum to the identity,	$U_k^{\dagger}U_k=\sum_X P^X_k\otimes I_L=I$, so each $U_k$, and hence $U=\bigoplus_kU_k$, is unitary. On declared inputs the third branch never fires: both class supports lie in $W^{A}_k\oplus W^{B}_k$, hence $\mathrm{Tr}(P^{\perp}_k\rho)=0$, and the extra level serves only to complete the readout to a unitary. Because the register is measured immediately and never reused, only the images of $|0\rangle_1$ enter: the register ends diagonal,
	\begin{equation}
		\rho_R=\sum_X \mathrm{Tr}\bigl(P^X_k\rho\bigr)\,|X\rangle\langle X|_l ,
	\end{equation}
	so the remaining columns of $W^{(1)}_l$ and $W^{(2)}_l$ are immaterial---any completion leaves the outcome probabilities unchanged. This unitary leaves every class-$A$ input in level $0$ of the readout, moves every class-$B$ input to level $1$, and moves the remaining subspace to level $2$. 
	
	The record register carries $\lceil\log_2(N+1)\rceil$ qubits, one of whose values, the \emph{empty tag}, is reserved for an input that carries no record (a register of $\lceil\log_2N\rceil$ qubits suffices when every member necessarily carries one).Every record value that names no prepared block---the empty tag, and any value never used in the preparation---selects the \emph{unassigned} branch, on which the circuit applies $U_{\varnothing}$: the Helstrom measurement of the class averages, which is optimal for the sample alone by \eqref{eq:12}. Its null sector contains $V^{\perp}$, where both class averages vanish and hence so does the class	difference $\Delta=\pi_A\varrho_A-\pi_B\varrho_B$; on that sector the two averages coincide, so how the sector is split between the two outcomes cannot change the error. Routing it to $\bot$ therefore costs nothing and fixes the branch at the POVM level, just as the third readout level fixed it at the unitary level: in both cases the extra outcome exists only to complete the operator, and no choice	is left free.
	
	When one tag qubit suffices---two prepared blocks, every member carrying a record---the circuit reduces to measuring that tag, from which the label follows through the declared identity it names. The circuit exploits the orthogonality of the input and it cannot create it (Lemma~1).

	\subsection{The dephasing gap of the readout}
	\label{sec:dephasing-gap}

	The readout of Eq.~\eqref{eq:readoutcircuit} decides by operations that commute with the dephasing of the input in the record basis, $\Phi(\rho)=\sum_kP_k\rho P_k$, where the projectors $P_k$ label the record values: its POVM elements are block diagonal. The statistics of any such readout on a delivered input $\rho$ coincide with those on the dephased input, $\Tr[F\rho]=\Tr[F\Phi(\rho)]$ for block-diagonal $F$, so the smallest error a record-block-diagonal readout can reach equals the Helstrom floor of the dephased problem. Comparing the two readout classes on one and the same input defines the dephasing gap
	\begin{equation}
		g:=\varepsilon_{\rm deph}-\varepsilon_{\rm coh}=\frac{1}{2}\bigl(\|\Delta\|_1-\|\Phi(\Delta)\|_1\bigr),
		\label{eq:cohgap}
	\end{equation}
	with $\varepsilon_{\rm coh}=\frac{1}{2}(1-\|\Delta\|_1)$ the joint-measurement optimum of Eq.~\eqref{eq:12} and $\Delta=\pi_A\varrho_A^{d}-\pi_B\varrho_B^{d}$ the prior-weighted difference of the delivered class states of Eq.~\eqref{eq:delerr}. In other words, the dephasing gap is the excess of the block-diagonal optimum over the coherent one. Three properties follow directly: First, $g\ge0$: the trace norm contracts under $\Phi$, so dephasing a fixed input can never lower its error---the comparison holds the input fixed and varies only the readout; what the record itself contributes to the error is quantified separately, by the resolution bound of Theorem~4. Second, $g$ vanishes exactly when the input carries no coherence across record values: $\Phi$ deletes only the off-diagonal blocks of $\Delta$, so the gap is the distinguishability carried by cross-record coherence---label information written into the phases between record values, which a joint measurement converts into populations and a block-diagonal readout never sees. Third, the record enters the gap twice: it fixes the block decomposition that defines $\Phi$, and it supplies the content of $\Delta$; the gap measures the mismatch between the two---an input coherent in its own record format, read by a protocol classical in the same format. On inputs with orthogonal records, $\Delta$ is already block diagonal and $g=0$: a classical readout loses nothing because nothing was stored in the coherence. The gap is maximal at the blind spot of Theorem~7, where $g=\frac12$.

	For pure states at equal priors the gap has a closed form. The delivered difference has a symmetric two-line spectrum, $\Delta=\lambda(P_+-P_-)$, with spectral weight $\lambda=\frac12\|\Delta\|_1$ and rank-one eigenprojections $P_\pm=|v_\pm\rangle\langle v_\pm|$; the eigenvectors $v_\pm$ are the two decision directions of the optimal measurement. For each record block $k$, write $W_k=\langle v_+|P_k|v_+\rangle+\langle v_-|P_k|v_-\rangle$ for the spectral weight carried by the block ($\sum_kW_k=2$) and $t_k=\langle v_+|P_k|v_-\rangle$ for the interference between the two decision directions within it. One has $\|\Phi(\Delta)\|_1=\lambda\sum_k\sqrt{W_k^2-4|t_k|^2}$ and
	\begin{equation}
		g=\frac{\lambda}{2}\sum_k\Bigl[W_k-\sqrt{W_k^2-4|t_k|^2}\Bigr],
		\label{eq:cohform}
	\end{equation}
	so $g=0$ if and only if every interference term $t_k$ vanishes; near $g=0$ the gap vanishes quadratically, $g\approx\lambda\sum_k|t_k|^2/W_k$; the unequal-prior case replaces the two spectral weights accordingly. Inputs with nonvanishing coherence but $g\equiv0$ (decoherence-immune inputs) exist; the zero set of $g$, its classification, and the complete theory of record-based readout are developed in a companion paper; the opposite extreme---pairs that lose everything and remain at the uninformed guess at every sample size---is Theorem~7 of Sec.~\ref{sec:discussion}. The present architecture, being block diagonal, loses precisely $g$.

	Moreover, this is not classical one-hot encoding (see Table~\ref{tab:records}), and the difference is not cosmetic. Basis encoding stores the class information in the support of the register---one definite value per sample---and then the register alone decides: the input is block diagonal, the gap vanishes identically, and the task is a lookup. Our framework also allows the information to sit in the register's amplitudes, or in the correlations between sample and register; for $\Phi^{\pm}$-type inputs both marginals are identical and the distinction lives entirely in the coherence, a case with no one-hot description and a maximal gap. What the construction requires is orthogonal tags, not a one-hot layout: a register of $\lceil\log_2(N+1)\rceil$ qubits suffices, and for two classes one qubit is necessary and sufficient. Nor is the register a preprocessing choice---by Theorem~2 neither circuits nor copies create the orthogonality---so it must be carried with the input and declared as part of it.

	\section{Bounds on certainty from missing resolution}\label{sec:bounds}

	In summary, the origin of the class information splits the protocols into two cases. In either case, however, the criterion is unchanged: certainty requires orthogonal supports. What differs is where that orthogonality comes from. In a label-blind protocol the auxiliary systems of the classifier are prepared independently of the class, so nothing beyond the encoded states can supply it; Proposition~1 and Theorem~2 then apply as stated, and certainty holds exactly when the encoded states have orthogonal supports. In a record-carrying protocol the input is the sample together with its records (Sec.~\ref{sec:purification}), so the records can supply what the encoding does not: each record carries the identity of its sample, and the class follows from it through the known label map. This case subdivides once more according to how much the records resolve: when they resolve every conflicting pair, Theorem~3 gives certainty; when the resolution they carry is incomplete, the bounds below quantify the residual error.

	An input consists of a sample and a record. Member $i$ of class $A$ (weight $p_i$) is encoded as $\rho_i\otimes\chi_{k_i}$, and member $j$ of class $B$ (weight $q_j$) as $\sigma_j\otimes\chi_{k_j}$. Here, $\chi_k$ is the record state of value $k$, and the class priors are $\pi_A,\pi_B$.

	The optimal single-shot error of a given joint input is the Helstrom error,
	\begin{equation}
		\varepsilon_{\rm coh}=\frac{1}{2}
		\Bigl(1-\bigl\|\pi_A\varrho_A^{d}-\pi_B\varrho_B^{d}\bigr\|_1\Bigr),
		\label{eq:delerr}
	\end{equation}
	where $\varrho_A^{d}=\sum_{i\in A}p_i\,\rho_i\otimes\chi_{k_i}$ and $\varrho_B^{d}$ defined analogously.

	Without records, the same expression with the sample states alone defines the blind value $\varepsilon_{\rm blind}$.

	When different record values occupy the same orthogonal state, $\chi_k=|k\rangle\langle k|$, records are still readable which means a single projective measurement of the register then identifies the value with certainty. We assume this from here on. The joint input is then block diagonal in the record, and we work block by block:
	\begin{equation}
		\rho_A=\sum_k a_k\,\tau_A^k\otimes\chi_k,\qquad
		a_k=\pi_A\!\!\sum_{i\in A:\,k_i=k}\!\!p_i,\qquad
		\sum_k a_k=\pi_A,
		\label{eq:blockdecomp}
	\end{equation}
	where $\tau_A^k$ is the normalized class-$A$ mixture inside block $k$, defined whenever $a_k>0$; a block with $a_k=0$ carries no class-$A$ term. The class-$B$ weights $b_k$ and states $\tau_B^k$ are defined likewise, and block $k$ carries the total weight $w_k=a_k+b_k$, so that $\sum_kw_k=1$. Readability is what makes this blockwise description exact: with the $\chi_k$ orthogonal the dephasing $\Phi$ acts as the identity, so no coherence between blocks is discarded. But the cost is the loss of the internal distinctiveness of the block.

	\begin{table*}[t]
		\caption{Records contribute to a decision in three ways, distinguished by where the class information sits: in the support of the register, in the block structure of a coherent state, or in the coherence between sample and register. A record value is \emph{class-exclusive} when $P_A(k)P_B(k)=0$ and \emph{conflicting} otherwise.}
		\label{tab:records}
		\begin{ruledtabular}
			\renewcommand{\arraystretch}{1.8}          
			\begin{tabular}{lll}
				Regime & Role of the record & Dephasing gap \\
				\hline
				\parbox[c]{3.6cm}{\raggedright Class-exclusive value}   
				& \parbox[c]{7.6cm}{\raggedright Retriever: reading the value gives the label}
				& $0$ \\
				\parbox[c]{3.6cm}{\raggedright Conflicting value}
				& \parbox[c]{7.6cm}{\raggedright Block divider: the sample decides within each block}
				& closed form \\
				\parbox[c]{3.6cm}{\raggedright Phase/entanglement encoding ($\Phi^{\pm}$-type)}
				& \parbox[c]{7.6cm}{\raggedright None: the record is part of the coherence}
				& $\tfrac12$ (maximal) \\
			\end{tabular}
		\end{ruledtabular}
	\end{table*}

	This settles when an input needs extra registers at all. Such a pair is precisely what the sample alone cannot separate. If the input contains one, no processing of the sample alone can decide with certainty (Proposition~1 and Theorem~2). Conversely, a record that resolves every conflicting pair restores certainty (Theorem~3), and one that resolves only part of them reduces the error blockwise, as quantified below.

	\medskip
	\noindent\textbf{Theorem 4 (exact resolution bound).}
	\emph{For inputs block-diagonal (readable) in the record basis, $\rho_C=\sum_k a_k\,\tau_C^k\otimes\chi_k$ with $\{\chi_k\}$ of mutually orthogonal support, the optimal single-shot error---equivalently, the optimum of the dephased problem---is}
	\begin{equation}
		\begin{split}
			\varepsilon_{\rm deph}
			&=\frac{1}{2}\Bigl(1-\sum_k\bigl\|a_k\tau_A^k-b_k\tau_B^k\bigr\|_1\Bigr)
			=\sum_k w_k\,\varepsilon_k,\\
			\varepsilon_k
			&=\frac{1}{2}\Bigl(1-\frac{\bigl\|a_k\tau_A^k-b_k\tau_B^k\bigr\|_1}{w_k}\Bigr),
		\end{split}
		\label{eq:blockbound}
	\end{equation}
	\emph{where the sum runs over the record values and $\varepsilon_k$ is the optimal error of the residual pair in block $k$.}
	\medskip

	\noindent\textbf{Corollary 1.} If the input is block diagonal in the record, $\Phi(\Delta)=\Delta$ and $\varepsilon_{\rm deph}=\varepsilon_{\rm coh}$: the blockwise value is then the exact optimum, and the dephasing gap vanishes.
	\medskip

	Equation~\eqref{eq:blockbound} separates resolution from decision: each record value contributes its own Helstrom error, and the optimum is attained by reading the record and then discriminating within the corresponding block(equivalently, by a POVM that is block diagonal in the record). Two limits are recovered as special cases. If the record separates every conflicting pair---no conflicting pair shares a record value---then within each block the two class supports are orthogonal, $\varepsilon_k=0$ for all $k$, and $\varepsilon=0$ (Theorem~3). If instead all members carry the same value, there is a single block whose states are the class averages, and $\varepsilon=\varepsilon_{\rm blind}$, the label-blind optimum of \eqref{eq:12}. Resolution is a resource that can only help: merging two record values is a channel on the register, so by the data-processing inequality the coarse-grained inputs has $\varepsilon'\ge\varepsilon$, while refining---splitting a value into two distinguishable ones---gives $\varepsilon'\le\varepsilon$.

	The bound depends only on the input. A class-independent unitary acting on the joint space---including any operation on the record---is a change of basis and leaves $\|\pi_A\varrho_A^{d}-\pi_B\varrho_B^{d}\|_1$ invariant. Non-unitary steps cannot increase the trace norm (data processing), so they cannot lower the optimal error. The optimal error for the delivered, block-diagonal input is therefore invariant under unitary processing and is a lower bound for every circuit of any depth; in particular, coherently mixing different record blocks cannot improve on the blockwise procedure. This statement concerns what a circuit can do to a fixed \emph{input}---one whose record values are definite, so that the input is block diagonal in the record. Nothing helps there: the same unitary acts on both class states, so their difference, and with it the trace norm that fixes the optimal error, is unchanged. A \emph{coherent input} is a different input: its class distinction sits in the coherence between record blocks, and a joint measurement across blocks beats every block-diagonal readout by exactly the dephasing gap (the $\Phi^{\pm}$ case of Sec.~\ref{sec:dephasing-gap}, where the gap is maximal).

	Two elementary cases give closed forms:

	Case 1. Erasure. The record resolves every conflicting pair. With probability $\eta$---independently of the class and of the member---it is retained, and with probability $1-\eta$ it is replaced by the empty tag, a state orthogonal to every record state. The erased members form a single block carrying the residual pair $(\varrho_A,\varrho_B)$ with weight $1-\eta$, whereas every retained block has orthogonal class supports and contributes $\varepsilon_k=0$. Hence
	\begin{equation}
		\varepsilon=(1-\eta)\,\varepsilon_{\rm blind}.
		\label{eq:erasure}
	\end{equation}
	Case 2. Overlapping records. Here the record is not block-diagonal, so the blockwise machinery does not apply and the pair is treated directly. For a single conflicting pair of pure sample states with equal priors whose record states overlap as $\langle\chi_A|\chi_B\rangle=\kappa$, the overlap of the two joint states is the product of the sample and record overlaps, $s\kappa$, and
	\begin{equation}
		\varepsilon=\frac{1}{2}\Bigl(1-\sqrt{1-s^2\kappa^2}\Bigr),
		\label{eq:softrecord}
	\end{equation}
	which reduces to certainty (Theorem~3) as $\kappa\to0$ and to the blind value as $\kappa\to1$. With $k$ copies of the sample and a single shared record, $s^{2}\kappa^{2}\to s^{2k}\kappa^{2}$, and the copy budget for a target error $\varepsilon$ becomes
	\begin{equation}
		k\;\ge\;\max\Bigl\{\,0,\;k^{\ast}(\varepsilon)-\ln(1/\kappa)/\ln(1/s)\,\Bigr\},
		\label{eq:copybudget}
	\end{equation}
	with $k^{\ast}$ the recordless budget of Theorem~2. A record of overlap $\kappa$ thus removes $\ln(1/\kappa)/\ln(1/s)$ copies from the budget---for $s=0.9$ and $\kappa=0.7$, one such record is worth $3.4$ copies---while a perfectly resolving record ($\kappa\to0$) needs no copies at all to reach $\varepsilon\to0$.

	\emph{The overlap as the parameter of the transition.} The two limits of Eq.~\eqref{eq:softrecord} frame the transition that decides where a one-shot decision draws its class information. At $\kappa=0$ the class is a deterministic function of the record value carried by the input---the decision is an index read---and this deterministic regime is quadratically robust: $\varepsilon=\frac14 s^{2}\kappa^{2}+O(\kappa^{4})$. As $\kappa\to1$ the record alone retains no class information---read alone it errs with $\frac12(1-\sqrt{1-\kappa^2})\to\frac12$---and the object's own overlap $s$ becomes the last carrier, at the blind value $\frac12(1-\sqrt{1-s^2})$. In between, the class qubit is supplied jointly by object and record: its convertibility against copies is fixed at the rate $\ln(1/\kappa)/\ln(1/s)$, and the conditional share $I(Y;R|S)$ of Theorem~5 accounts for the transfer where $Y\in\{A,B\}$ is the class label, with $\Pr[Y=A]=\pi_A$; $S$ and $R$ denote the sample and the record. And $D=(S,R)$ is the data at the protocol's disposal. For a single conflicting pair the accessible information is $I(Y;D)=h_2\bigl((1-s\kappa)/2\bigr)$, which decreases from one bit at $\kappa=0$ to $h_2\bigl((1-s)/2\bigr)$ at $\kappa=1$, and no readout can increase it.

	These bounds and criteria are exact, but each is state-dependent: evaluating any of them requires quantities of the given states---overlaps, trace distances, Gram matrices. It is therefore natural to ask how much of the limit survives if the states are summarized by a single number, the information the input carries about the label. For a quantum input this is the Holevo information
	\begin{equation}
		\begin{split}
			I(Y;D)&:=\chi\bigl(\{\pi_A,\varrho_A^{d};\pi_B,\varrho_B^{d}\}\bigr)\\
			&=S(\varrho^{d})-\pi_A S(\varrho_A^{d})-\pi_B S(\varrho_B^{d}),
		\end{split}
		\label{eq:holevo}
	\end{equation}
	with $\varrho^{d}=\pi_A\varrho_A^{d}+\pi_B\varrho_B^{d}$ and $S$ the von Neumann entropy; for $n$ copies of the input the class states are replaced by their $n$-fold tensor powers. The Holevo bound \cite{holevo1973} limits every output $M$ by this data, $I(Y;M)\le I(Y;D)$: no circuit, measurement, or post-processing can add label information to the data. Fano's inequality requires $I(Y;M)\ge h_2(\pi_A)-h_2(\varepsilon)$ of a protocol of error $\varepsilon$, hence
	\begin{equation}
		\varepsilon\;\ge\;h_2^{-1}\Bigl(h_2(\pi_A)-I(Y;D)\Bigr),
		\label{eq:fanobound}
	\end{equation}
	a lower bound that uses the Holevo information alone, independent of state geometry and of implementation.

	This bound is necessary but not sufficient, and it is generally loose. It ignores geometry: orthogonal pure states at priors $(0.25,0.75)$ and overlapping pure states with $s=0.5$ at equal priors both carry $I(Y;D)=0.81$ bit, yet the first is decided with certainty and the second errs with $0.067$. It also weakens as copies are added without ever switching off. For a pure pair at equal priors the $n$-copy value is $I(Y;D)=h_2\bigl((1-s^{n})/2\bigr)$, which tends to $H(Y)=1$ bit but never reaches it, so the bound remains informative at every finite $n$ and degrades only asymptotically: at $n=4$ and $s=0.9$ it certifies $\varepsilon\ge0.063$, while the true error is still $0.123$.

	\medskip
	\noindent\textbf{Theorem 5 (information bound).}
	\emph{Any protocol acting on the data $D$---any circuit, any measurements, any classical post-processing, any number of copies---achieves error $\varepsilon$ only if}
	\begin{equation}
		h_2(\pi_A)-h_2(\varepsilon)\;\le\;I(Y;D),
		\label{eq:infobound}
	\end{equation}
	\emph{where $h_2$ is the binary entropy, $h_2^{-1}$ its inverse on $[0,\frac12]$, $Y$ the class label and $D$ the data at the protocol's disposal. For balanced priors this reads $1-h_2(\varepsilon)\le I(Y;D)$, that is, $\varepsilon\ge h_2^{-1}\bigl(1-I(Y;D)\bigr)$.}
	\medskip

	The bound is independent of implementation and constrains the class information that the input must carry. It is necessary but not sufficient due to the neglect of geometric information about the input states. Two features fix its strength. First, it is tight at certainty: since $I(Y;D)\le H(Y)$ with equality if and only if the class states have orthogonal supports, $\varepsilon=0$ forces $I(Y;D)=H(Y)$, so the orthogonality criterion of Proposition~1 is recovered from information alone. Second, it is weakly quantitative when it is far from certainty: a protocol claiming error $\varepsilon$ requires a declared input carrying at least $h_2(\pi_A)-h_2(\varepsilon)$ bits about the label. By the chain rule $I(Y;D)=I(Y;S)+I(Y;R|S)$: the sample provides its own share $I(Y;S)$, and a record contributes only what the sample does not already provide, $I(Y;R|S)$.

	The register of Sec.~\ref{sec:purification} enters both of its functions through a single quantity. Write $G_{ij}=\langle i|j\rangle_R$ for the Gram matrix of the register states, normalized so that $G=I$ when the register is orthogonal. \emph{Resolution.} For a conflicting pair $(i,j)$ the two joint states are products, so their overlap is the product of the sample and register overlaps $s_{ij}G_{ij}$ and only the modulus $|G_{ij}|$ enters the error, the phase of $G_{ij}$ being harmless. For a single pair this gives the exact residual error $\frac{1}{2}(1-\sqrt{1-|s_{ij}G_{ij}|^{2}})$ of Eq.~\eqref{eq:softrecord}. In general the same factor multiplies the relevant overlap inside the exact expressions, Theorem~4 supplying the dephased value $\varepsilon_{\rm deph}$ once the register overlaps and its excess over the coherent optimum is the dephasing gap $g$. \emph{Unitarity.} The multiplexed preparation $U=\sum_i|i\rangle\langle i|_R\otimes V_i$ is written through the register projectors $|i\rangle\langle i|$, which resolve the identity exactly when the register states are orthonormal. With overlaps no such decomposition exists, the block structure is only approximate, and two register states of overlap $|G_{ij}|$ are distinguishable only to within the Helstrom error $\frac{1}{2}(1-\sqrt{1-|G_{ij}|^{2}})$. Both functions are exact for an orthogonal register, and both fail when register states coincide---where the values are not distinguishable and no record exists (Lemma~1).

	\section{From a dataset to the classification}\label{sec:arch}

	The theorems so far bound what any classifier can do; a classifier, however, begins with a dataset. This section follows one dataset through the whole protocol (encoding, optimal processing, testing) and collects the sources of the residual error. The processing is taken optimal, so every remaining error is a property of the input itself.

	\emph{The dataset.} Samples $x_i$ ($i=1,\dots,N$) with labels $y_i\in\{A,B\}$ and empirical weights $p_i\ge0$ normalized over the full dataset, $\sum_{i=1}^N p_i=1$; the class priors are therefore $\pi_A=\sum_{i\in A}p_i$ and $\pi_B=\sum_{i\in B}p_i$. All weights below are of this joint kind, so that a block weight is the plain sum $a_k=\sum_{i\in A:\,k_i=k}p_i$ over its class. Members of opposite classes may have overlapping states---an intrinsic property of the dataset, fixed before any classifier exists.

	\emph{The encoding.} Fixed maps write the dataset into quantum states: a sample becomes a state $|\psi_i\rangle=|\psi(x_i)\rangle$ (through any fixed embedding), its identity a record state $|i\rangle$, its label a label state $|y_i\rangle$, and its weight an amplitude $\sqrt{p_i}$. The dataset is stored once, as one coherent state,
	\begin{equation}
		|\mathcal{D}\rangle=\sum_i\sqrt{p_i}\,
		|\psi_i\rangle_S\otimes|i\rangle_R\otimes|y_i\rangle_Y ,
		\label{eq:labeledref}
	\end{equation}
	whose label register costs one qubit in total. We refer to $|\mathcal{D}\rangle$ as the reference; its label register is a separate system from the readout $l$ of Sec.~\ref{sec:purification}. Note that the identity basis $\{|i\rangle_R\}$ is orthogonal by construction: it is a storage basis, chosen by the encoding, not the record $\chi_k$ of Secs.~\ref{sec:purification}--\ref{sec:bounds}, whose values may overlap and whose Gram matrix $G$ quantifies the loss. The two lie on opposite sides of the input/processor divide---the dataset is given, its encoding is ours---and since the reference can only determine which POVM is implemented (Appendix~\ref{app:povm}), an orthogonal storage basis is without loss of generality. Grouped by class, the same state reads $\sqrt{\pi_A}\,|\Psi_A\rangle|A\rangle_Y+\sqrt{\pi_B}\,|\Psi_B\rangle|B\rangle_Y$, with $|\Psi_A\rangle=\pi_A^{-1/2}\sum_{i\in A}\sqrt{p_i}\,|\psi_i\rangle_S|i\rangle_R$ and $|\Psi_B\rangle$ defined alike; since the $|i\rangle_R$ are orthogonal, tracing out $R$ returns the class state, so the reference holds the two class purifications of Sec.~\ref{sec:purification} in one register.

	\emph{Optimal processing.} A test object enters alone ($|\varphi\rangle$, or a mixed state $\rho_{\rm test}$) with no label and no record beyond what its own input carries; we call it bare in that case. The dataset enters the protocol classically---it fixes the circuit and the reference state---and conditioning on it leaves the test object and the apparatus uncorrelated. The classifier is a fixed circuit $U$ that couples the test object to the reference and ends in one measurement. Write $\rho_{\mathcal{A}}$ for the fixed state of the apparatus---the reference together with the classifier's ancillas, the readout $l$ among them---and $\{M_k\}$ for the measurement. Since the apparatus is independent of the test object, every such circuit induces a POVM on the test input alone,
	\begin{equation}		\label{eq:povmreduce}
		\begin{split}  \Lambda_k=\Tr_{\mathcal{A}}\Bigl[\bigl(I\otimes\sqrt{\rho_{\mathcal{A}}}\bigr)\,U^{\dagger}M_kU\,\bigl(I\otimes\sqrt{\rho_{\mathcal{A}}}\bigr)\Bigr],\\
		\Lambda_k\ge0,\quad \sum_k\Lambda_k=I,	
		\end{split}
	\end{equation}
	the symmetric form making positivity manifest and completeness following from $\sum_kM_k=I$. The apparatus therefore determines which POVM is implemented---the same one for every test sample---but it cannot add resolution. In particular it cannot be used to look up the label of a test object: the apparatus and the test object are uncorrelated and their joint state is a product (Appendix~\ref{app:povm}). Whether a protocol consults the reference at the test or sets it aside is thus a matter of implementation, not of attainable accuracy. We therefore analyze the optimal processing: the best POVM the given input admits, so that whatever error remains is a property of the input. The reference is consumed by the test it assists---one copy per shot, in line with the one-shot setting. The same holds for a variational implementation. A parameterized circuit trained on the dataset is still a fixed apparatus acting on the test object, and therefore still realizes a POVM on it: training selects that POVM, exactly as preparing the reference does. The two pictures differ only in where the dataset lives---coherently in the reference, or classically in the circuit parameters. We use the reference because it makes this geometry explicit: it purifies the class states, and the absence of added resolution then follows in two lines from a fixed apparatus and the product structure of the test-time state. For a circuit family that is not universal the variational route can of course fall short, whereas the reference construction attains the optimum directly.

	When the geometry is known, this optimum is constructed rather than searched for. If the test input carries records, it is the blockwise measurement of Theorem~4, realized by the record-controlled circuit of Sec.~\ref{sec:purification}; if the test object is bare, it is the Helstrom measurement of the prior-weighted class states \cite{helstrom1976}---for two pure states, the projections onto the positive and negative eigenspaces of $\pi_A|\psi\rangle\langle\psi|-\pi_B|\sigma\rangle\langle\sigma|$, the kernel being assigned arbitrarily, since it does not affect the error. No training is needed at this level: the circuit is built directly from the geometry.

	The variational circuit is the practical compromise. It applies when the geometry must be learned from data: a fixed ansatz is trained once on the reference, and its error approaches the same optimum from above. Each training sample is drawn exactly as a test member arrives---with the record it carries, or without one. The labels enter the cost function only. Anything else in the circuit is classifier-side and label-blind: ancillas held in a fixed state, which by Lemma~1 leaves the attainable bound unchanged. The two routes are separated by one inequality. The explicit construction supplies the exact value the input admits. The variational result is that value plus a nonnegative gap, with two parts: the approximation error of the circuit and the estimation error of the geometry. Training shrinks the gap, but it never drives the total below the explicit value. Therefore, a measured error below the explicit value cannot come from a better classifier. It witnesses an undeclared channel in the input---provided the scoring is honest: every outcome scored, every abstention counted as an error, enough samples to exclude statistical fluctuation.

	\emph{The test.} A single test object has three possible outcomes: $A$, $B$, or $\bot$---a definite label, or none at all. A test set is processed member by member, and which of the branches below applies to a member depends only on what that member carries. What it carries is a physical property of the test input, not a modelling choice. Moreover, one distinction decides what counts as a record. Any fixed structure accompanying an input---including a uniform sum over the record values---can equally be prepared on the classifier's side, and by Lemma~1 the attainable bound is blind to it. Only structure correlated with the object changes what is attainable; that is what makes a record genuine.

	In other words, for quantum tasks encoded from classical data, the optimal single-shot error of a quantum classifier is exactly the Helstrom value of the test input: the explicit construction attains it, variational training approaches it from above, and no circuit or protocol crosses it---because resolving power can only come from what the input carries. Classical inputs are informationally poor: the object is computable from a classical description, so they carry at most classical records (provenance); coherent records exist only for quantum-native inputs, where a preparation process entangles its product with a register of its own. This gives a mechanistic theoretical account of an empirical fact---the demonstrated advantages of quantum learning have so far appeared only on quantum data. Within the present framework, one half of that observation is itself a theorem: an input without records offers no input-side resolving power for a quantum classifier to exploit; if an advantage exists for classical inputs, it must come from an axis other than information.

	As a numerical illustration, with $s=0.9$: the minimal error of a bare pair is $0.2821$ and a shared record of overlap $\kappa=0.7$ reduces it to $0.1117$. With the same record, the copy cost for $\varepsilon=0.05$ drops from $8$ with bare pair to $5$ with record---the record replaces $\ln(1/\kappa)/\ln(1/s)\approx3.4$ copies (the subtraction is done on the unrounded budgets; the result is rounded up to whole copies).

	\section{Numerical certification on synthetic ensembles}\label{sec:numcert}
	
	Every result above is a function of invariants: the class states enter through their overlaps and priors, the records through the Gram matrix of their states, and the readout through the regions $W^A_k,W^B_k$. A synthetic ensemble specified by these invariants alone is therefore not a simplified model but a direct realization of the theoretical object, and each check below verifies one theorem. All computations are performed at the POVM level (the optimal measurements are constructed, not searched), so the exact values contain no optimization gap.
	
\begin{figure*}[t]
		\includegraphics[width=0.9\textwidth]{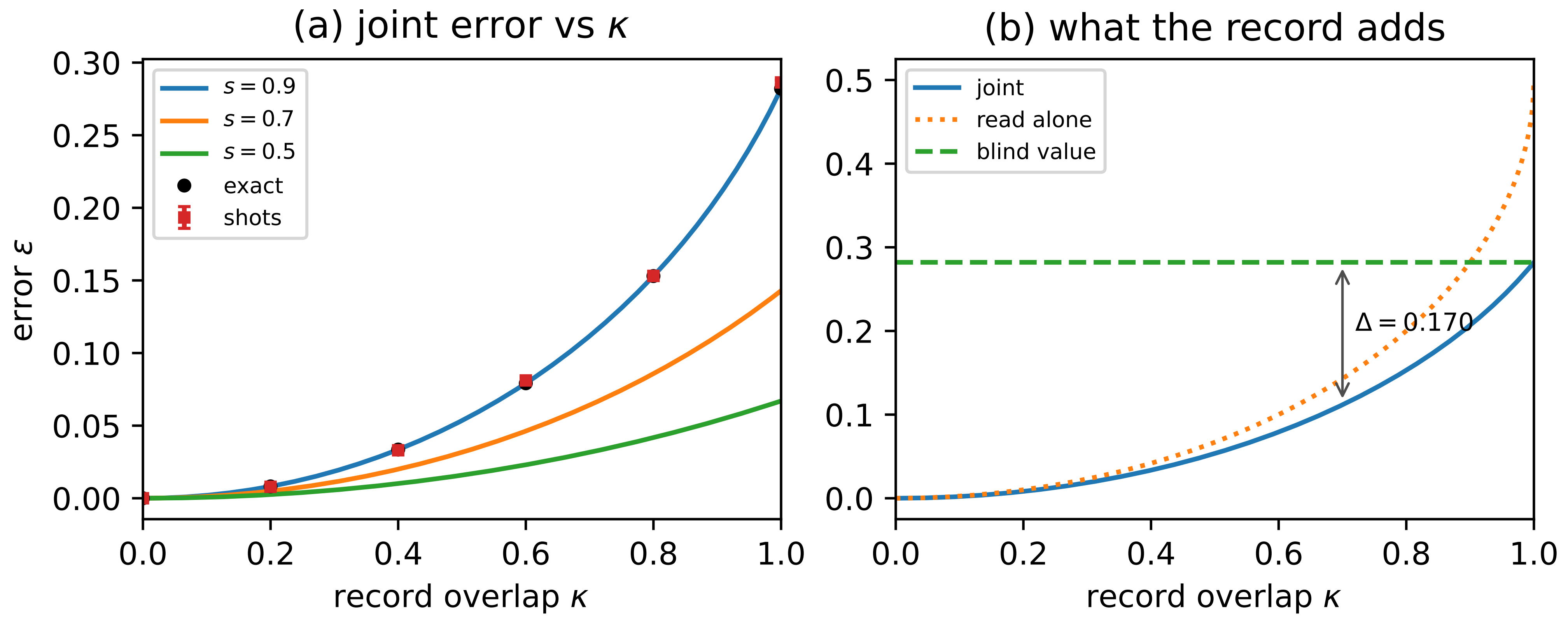}
		\caption{Tightness of the soft-record law \eqref{eq:softrecord}. (a) Optimal error of the joint (object$\otimes$record) input versus the record overlap $\kappa$ for $s=0.9,\,0.7,\,0.5$: exact values (dots), finite-shot estimates (squares), and the closed form $\frac{1}{2}(1-\sqrt{1-s^{2}\kappa^{2}})$ (lines). (b) For $s=0.9$, the joint curve between the blind value and the read-alone value $\frac{1}{2}(1-\sqrt{1-\kappa^{2}})$.}
		\label{fig:numcert_a}
	\end{figure*}

	Figure~\ref{fig:numcert_a} verifies the soft-record law \eqref{eq:softrecord}. For $s=0.9,\,0.7,\,0.5$, the optimal error of the joint (object$\otimes$record) input, obtained by diagonalizing $\pi_A\varrho_A-\pi_B\varrho_B$ directly, falls on $\frac{1}{2}(1-\sqrt{1-s^{2}\kappa^{2}})$ to machine precision ($10^{-16}$), and finite-shot estimates scatter around it within their statistical error. The blind value and the value read from the record alone, $\frac{1}{2}(1-\sqrt{1-\kappa^{2}})$, bracket the share that joint processing adds.
	
\begin{figure*}[t]
		\includegraphics[width=0.9\textwidth]{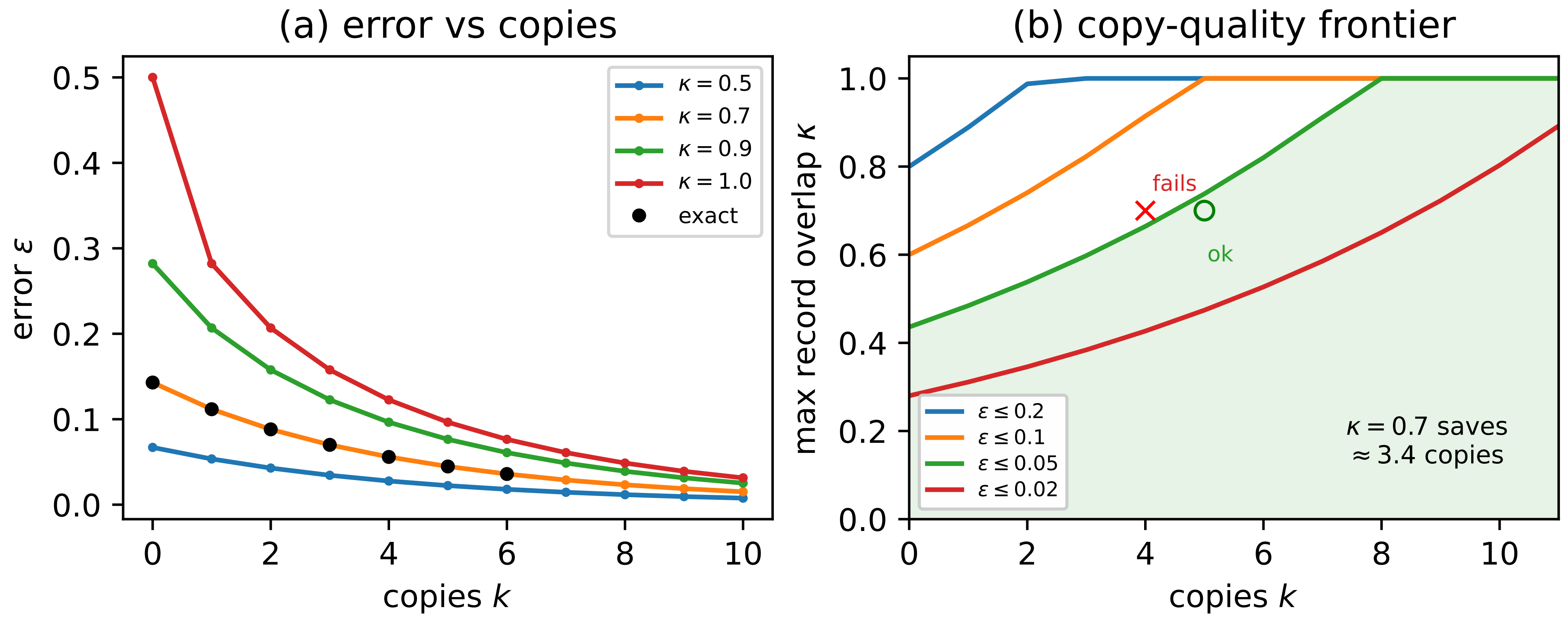}
		\caption{(a) Optimal error versus the number of copies for several record overlaps ($s=0.9$), with closed forms in $(s^{k}\kappa)^{2}$. (b) Copy-quality frontier: the boundary $\kappa=\sqrt{4\varepsilon(1-\varepsilon)}/s^{k}$; the marked points $(k,\kappa)=(5,0.7)$ and $(4,0.7)$ lie inside and outside $\varepsilon\le0.05$.}
		\label{fig:numcert_b}
	\end{figure*}

	Figure~\ref{fig:numcert_b} turns to copies. The error follows the closed form in the squared overlap $s^{2k}\kappa^{2}$, and the equal-error frontier $\kappa=\sqrt{4\varepsilon(1-\varepsilon)}/s^{k}$ separates the achievable combinations: for $s=0.9$ and $\varepsilon=0.05$, eight recordless copies, five with a record of overlap $\kappa=0.7$---the record replacing $\ln(1/\kappa)/\ln(1/s)\approx3.4$ copies, the operational content of the budget of Sec.~\ref{sec:bounds}.
	
\begin{figure*}[t]
		\includegraphics[width=0.72\textwidth]{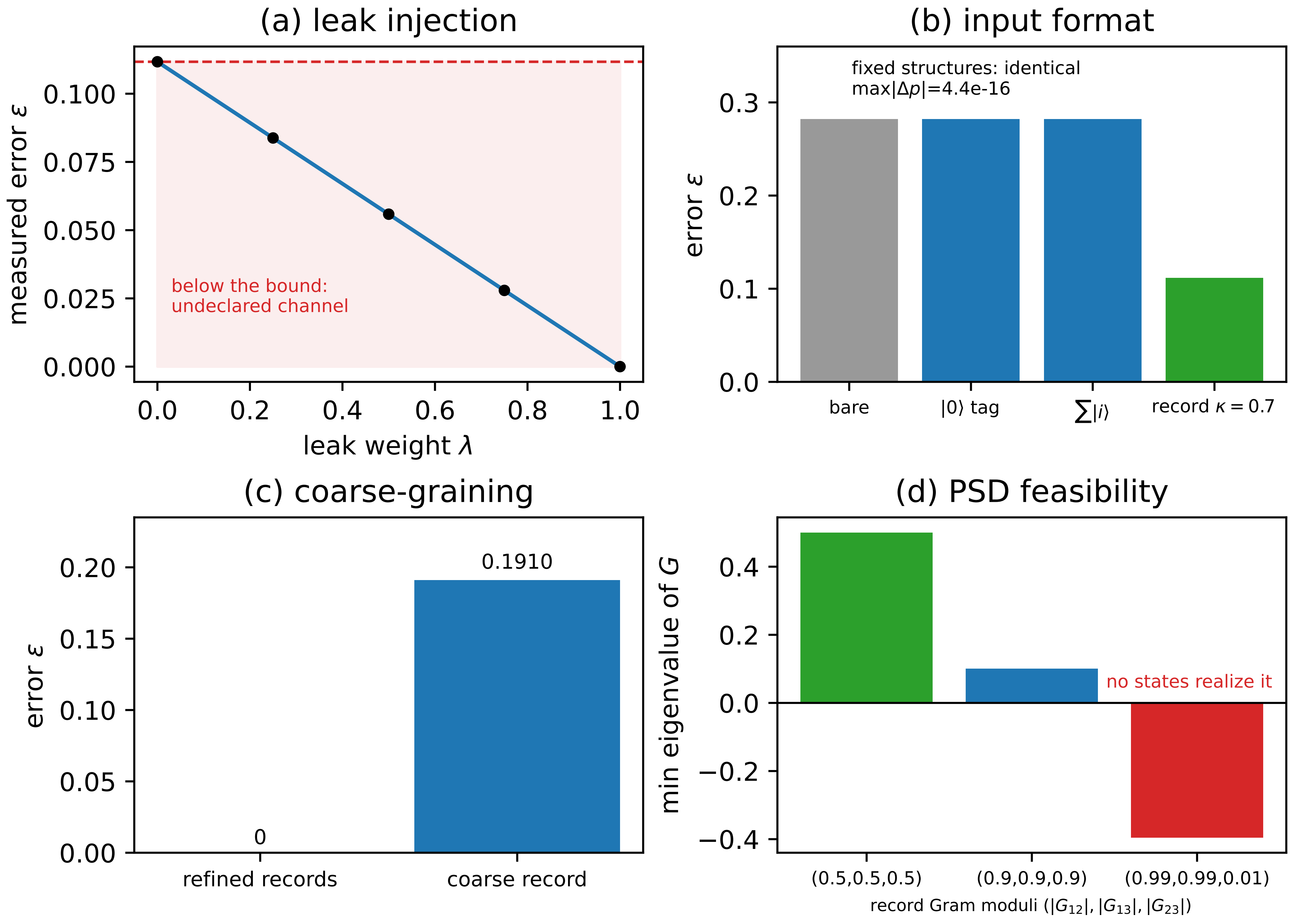}
		\caption{Checks of the declared description. (a) Undeclared label channel: $\varepsilon=(1-\lambda)\varepsilon_{\rm declared}$ in the leaked weight. (b) Input format: fixed classifier-side structure versus a record carried with the input; the fixed structures are identical to the bare case to $4\times10^{-16}$. (c) Record coarse-graining: refining the record cannot increase the error. (d) PSD feasibility of record prescriptions: minimum eigenvalue of the unit-diagonal record Gram for the off-diagonal moduli marked on the axis (overlaps of the value-$1$ with value-$2$, value-$1$ with value-$3$, and value-$2$ with value-$3$ states); a negative value is realized by no states.}
		\label{fig:numcert_c}
	\end{figure*}

	Figure~\ref{fig:numcert_c} collects four checks of the declared description. (a) An undeclared label-correlated channel reduces the measured error exactly as $(1-\lambda)\varepsilon$ where $\epsilon$ is the optimum of the declared input in the leaked weight $\lambda$: a value below the declared bound witnesses a channel that the description omits. (b) Replacing a record carried by the input by classifier-side fixed structure leaves the reachable statistics unchanged to $4\times10^{-16}$---the operational form of Lemma~1. (c) Coarse-graining cannot decrease the error, and refining cannot increase it (Theorem~4). (d) A record Gram prescription that is not positive semidefinite is realized by no states: $\kappa$ is a physical parameter of the input, fixed by the sample.
	
	Table~\ref{tab:numcert} collects the sources of error of Sec.~\ref{sec:arch} on one synthetic instance ($s=0.9$): the bare pair, a shared record, the copy budget, a coarse record, and a domain input, with exact values, finite-shot values, and the analytic bound. The domain row reports the abstention rate $P(\bot)=\mathrm{Tr}[P^{\bot}\rho_{\rm test}]$, which accompanies the error rather than replacing it.
	
	Finally, the readout circuit of Sec.~\ref{sec:purification}, Eq.~\eqref{eq:readoutcircuit}, was compiled and executed on a small instance (MindQuantum simulator): three records plus the empty tag in a two-qubit record register, a two-qubit object, and a two-qubit readout encoding $\{A,B,\bot\}$. One measurement of the readout returns the label with certainty for every member; an object outside $W^A_k\cup W^B_k$ reaches the third outcome, with partial support split by projection weights; the empty tag enters the recordless branch $U_{\varnothing}$, whose statistics reproduce the blind Helstrom pair at every test state; and the same object is certified with record value $1$ and withheld with record value $0$. The circuit also compiles $62$ elementary gates that reproduce the target on every prepared input and a generic unitary synthesis of the same instance costs about seven thousand gates and reproduces it only to single precision ($4\times10^{-5}$).
	
	\begin{table*}[t]
		\caption{Numerical certification on synthetic ensembles ($s=0.9$; all inputs enter through their Gram data alone). Exact values are at the POVM level; shot columns are $2\times10^{4}$ shots. The domain row reports the abstention rate $P(\bot)$.}
		\label{tab:numcert}
		\begin{ruledtabular}
			\begin{tabular}{lcccc}
			input & exact & shots & analytic bound & gap \\
			\hline
				bare pair & $0.28206$ & $0.2808(0.0020)$ & $\frac{1}{2}(1-\sqrt{1-s^{2}})$ & $0$ \\
				record $\kappa=0.7$ & $0.11170$ & $0.1122(0.0018)$ & Thm.~4 (Case 2) & $0$ \\
				$+k=5$ copies & $0.04471$ & $0.0449(0.0006)$ & Thm.~2 with $s^{2k}\kappa^{2}$ & $0$ \\
				coarse record & $0.19103$ & -- & Thm.~4 blockwise & $0$ \\
				domain input ($\lambda=0.25$) & $0.25000$ & -- & $P(\bot)=\mathrm{Tr}[P^{\bot}\rho]$ & $0$ \\
			\end{tabular}
		\end{ruledtabular}
	\end{table*}

	\section{Experimental certification from a finite sample}\label{sec:cert}
	
	The reporting rule of Sec.~\ref{sec:arch}---an error below the declared bound witnesses an undeclared channel---presumes that the bound is known exactly and that test data are unlimited but practice has neither. However the declaration is a statement about an ensemble, so copies of the input are drawn for inspection, i.e. this is certification, not classification, so it does not touch the one-shot limit. Therefore, this section illustrates certification with finite-sample guarantees. Finitely many calibration copies yield a two-sided certificate, a confidence interval for the optimal error (Eq.~\eqref{eq:certestimates}). The scored outcomes support a one-sided test for a leak, with controlled false-alarm and detection probabilities, at a sample size whose scaling in the leak is optimal (Theorem~6).
	
	Consider an input declared in the soft-record form of Case~2: object overlap $s$, record overlap $\kappa$, and declared optimal error $\varepsilon(s,\kappa)=\frac{1}{2}(1-\sqrt{1-s^{2}\kappa^{2}})$ of Eq.~\eqref{eq:softrecord} (for general priors, $s^{2}$ is replaced by $4\pi_A\pi_Bs^{2}$; the priors are part of the declaration, and must be calibrated as well if they are not). The verifier draws $m$ copies of each class-conditional object state and of each record state---drawn from the source, separately from the test object, so they inform the verifier about the source, not the test instance---and runs $m$ SWAP tests on the object pair and $m$ on the record pair \cite{buhrman2001}. Each test returns $\pm1$ with mean $\Tr(\rho\sigma)$, which for the pure states of Case~2 is the squared overlap. (For mixed states the SWAP test returns the Hilbert-Schmidt inner product, so the estimator must be matched to the quantity entering the bound.) Hoeffding's inequality \cite{hoeffding1963}, with a union bound over the two estimates, gives with probability at least $1-\delta$
	\begin{equation}
		|\hat s^{2}-s^{2}|\le h_m,\quad
		|\hat\kappa^{2}-\kappa^{2}|\le h_m,\quad
		h_m=\sqrt{2\ln(4/\delta)/m}.
		\label{eq:certestimates}
	\end{equation}
	with both estimates clipped to $[0,1]$. Propagating to $F=s^{2}\kappa^{2}$ gives $|\hat F-F|\le h_m(s^{2}+\kappa^{2})+h_m^{2}$, and since $d\varepsilon/dF=1/(4\sqrt{1-F})$, the certified interval for $\varepsilon$ has half-width $\Theta(m^{-1/2})\,(s^{2}+\kappa^{2})/(4\sqrt{1-F})$, with a constant that grows as the classes become indistinguishable, $F\to1$.
	
	\medskip
	\noindent\textbf{Theorem 6 (finite-sample certification).}
	\emph{Fix failure probabilities $\delta,\delta',\delta''\in(0,1)$---for the certificate, the additional false alarm, and the additional missed detection---and a sensitivity $\lambda\in(0,1)$; let $m$ denote the number of calibration pairs and $n$ the number of scored test inputs. On the event \eqref{eq:certestimates}, write $(y)_{+}=\max\{0,y\}$ and}
	\begin{equation}
		\begin{split}
			x_{-}&=(\hat s^{2}-h_m)_{+}(\hat\kappa^{2}-h_m)_{+},\\
			x_{+}&=\min\bigl\{1,(\hat s^{2}+h_m)(\hat\kappa^{2}+h_m)\bigr\},
		\end{split}
		\label{eq:certproducts}
	\end{equation}
	\emph{with $\varepsilon_{\pm}=\frac{1}{2}(1-\sqrt{1-x_{\pm}})$.}
	\begin{itemize}
	\item[(i)] (Confidence interval.) \emph{With probability at least $1-\delta$ the true optimal error lies in $\varepsilon_{-}\le\varepsilon(s,\kappa)\le\varepsilon_{+}$.}
	\item[(ii)] (One-sided hypothesis test.) \emph{Score $n$ test inputs by the declared classifier---every outcome counted, abstentions included---and let $\hat\varepsilon$ be the empirical error rate. Declare a witness whenever $\hat\varepsilon<\varepsilon_{-}-u$ with $u=\lambda\varepsilon_{+}/3$. Then a faithful input raises a false alarm with probability at most $\delta+\delta'$, and a label-correlated channel that reduces the scored error to $(1-\lambda)\varepsilon(s,\kappa)$---the reduction being relative to the optimum, not to the realized rate---and that leaves the calibration copies untouched (otherwise the certificate itself would shift and the test is void) is detected with probability at least $1-\delta-\delta''$, provided}
	\begin{equation}
		\begin{split}
			m&\;\ge\;\frac{9\ln(4/\delta)\,(s^{2}+\kappa^{2}+1)^{2}}{2(1-x_{+})\,\lambda^{2}\varepsilon_{+}^{2}},\\
			n&\;\ge\;\frac{20\max\bigl\{\ln(1/\delta'),\ln(1/\delta'')\bigr\}}{\lambda^{2}\varepsilon_{+}}.
		\end{split}
		\label{eq:certcost}
	\end{equation}
	\item[(iii)] (Optimal scaling.) \emph{Let $\nu\in(0,\frac12)$ be the total failure probability of an arbitrary test of the two hypotheses---the sum of its false-alarm and missed-detection probabilities. This is a budget distinct from $\delta,\delta',\delta''$, which parametrize the specific test of (ii). Any such test requires $n\ge\ln[1/(2\nu)]/D$ (a standard weak-converse form of the Chernoff-Stein bound; tightening the prefactor changes only this logarithmic term), with $D=D_{\rm KL}\bigl(\mathrm{Ber}(\varepsilon_{-})\,\|\,\mathrm{Ber}((1-\lambda)\varepsilon_{+})\bigr)$, the divergence of the least favorable pair; under the width condition $\varepsilon_{+}-\varepsilon_{-}\le\lambda\varepsilon_{+}/3$, $D=c\,\lambda^{2}\varepsilon/[2(1-\varepsilon)]+O(\lambda^{3}\varepsilon)$ with $\varepsilon\in[\varepsilon_{-},\varepsilon_{+}]$ and $c\in[\frac49,1]$; the sufficient size of Eq.~\eqref{eq:certcost} and this necessary size then agree to leading order in $\lambda$ up to a constant factor at fixed confidence levels, so the $\lambda^{-2}\varepsilon^{-1}$ scaling of the witness test is optimal.}
	\end{itemize}
	\medskip
	
	The complete proof is collected in Appendix~\ref{app:thm6}: Step~1 pairs the estimates into the certificate (i); Step~2 derives the width condition from the calibration size; Steps~3--4 convert Bernstein tails at the sample sizes \eqref{eq:certcost} into the false-alarm and detection guarantees (ii); and Step~5 proves the two-point bound (iii).
	
	The equal split of the slack $\lambda\varepsilon_+$---one part of certificate width, one part of margin on each side---is a convention, not an assumption. For any $\theta\in(0,1)$, the width condition $\varepsilon_+-\varepsilon_-\le\theta\lambda\varepsilon_+$ with margin $u=(1-\theta)\lambda\varepsilon_+/2$ carries the same false-alarm and detection guarantees, with the sample sizes of Eq.~\eqref{eq:certcost} rescaled as $m\propto\theta^{-2}$ and $n\propto(1-\theta)^{-2}$, and with the $\lambda^{-2}\varepsilon^{-1}$ scaling of item~(iii) unchanged. The choice $\theta=\frac13$ splits the slack into three equal parts and is adopted here for symmetry; if one side is the scarcer resource, $\theta$ may be moved, the cost-optimal split balancing budgets $A\theta^{-2}$ and $B(1-\theta)^{-2}$ according to $\theta/(1-\theta)=(A/B)^{1/3}$. The threshold $\varepsilon_--u$ is fixed by the declared sensitivity $\lambda$ and the certificate alone, so no judgment enters the certification.
	
	The protocol was simulated end to end on the standard instance ($s=0.9$, $\kappa=0.7$, $\varepsilon=0.1117$; $\delta=\delta'=\delta''=0.05$). The certificate covered the true error in each of $2\times10^{4}$ trials (the interval is conservative) with a mean width of $0.018$ at $m=2\times10^{4}$ calibration pairs; the witness test at $\lambda=1/2$ ($m=5.5\times10^{4}$, $n=2146$) produced a false alarm on a faithful input in $10^{-4}$ of the trials and detected the leak in all of them; at $\lambda=1/5$, $m=3.5\times10^{5}$, $n=1.3\times10^{4}$ outcomes suffice. The sufficient sizes stay within a factor of about thirty of the two-point bound in (iii). Together the two parts make the reporting rule executable: the declared bound is certified from copies, and an input that outperforms its declaration is reported as an undeclared channel.
	
	\emph{Execution on a noisy simulator.}---The same certification was also executed end to end at the circuit level, on a recordless pair with $s=0.9$ ($\varepsilon_0=0.2821$) at $m=n=2\times10^{5}$ and $\delta=0.05$, on a statevector simulator in which every elementary operation is followed by a depolarizing channel of strength $p$ and the readout by a bit flip of the same strength. Each point is an independent run of the full protocol, for $p\in\{0,0.001,0.0025,0.005,0.01,0.02\}$. This exercises the single-parameter branch of Theorem~6: a recordless pair has no $\kappa$ to estimate, so the half-width of Eq.~\eqref{eq:certestimates} would read $\sqrt{2\ln(2/\delta)/m}=0.0061$; we keep the conservative two-parameter value $\sqrt{2\ln(4/\delta)/m}=0.0066$. The calibration test reports $\hat s^{2}=0.8103$ without noise and $0.7163$ at $p=0.02$. In other words, the channel dilutes the copies, and the certificate moves with the diluted estimates.
	
	Two consequences follow. First, the certificate refers to the pair as presented---that is, it tracks the state. Therefore dilution makes it optimistic relative to the declaration ($\hat s^{2}$: $0.8103\to0.7163$ and $\varepsilon_{+}$: $0.2861\to0.2368$ at $p=0.02$). Noise on the calibration circuits alone would thus make the bound too small---weakening detection, not causing false alarms. Second, the scored error of the faithful input rises from $0.2822$ to $0.2978$, and no false alarm occurs at any noise level.
	
	An undeclared channel that resolves a fraction $\lambda$ of the inputs---prepared operationally in the Helstrom eigenstates of the pair, so that the mixture's optimal error is exactly $(1-\lambda)\varepsilon_0$---is detected for $\lambda=1/2$ at every noise level tested, with the margin narrowing from $0.0890$ to $0.0235$, and for $\lambda=1/5$ up to $p=0.005$ (margin $+0.0173$); it is lost at $p=0.01$ (margin $-0.0021$). The failure is a joint effect of undeclared channel and noise. On one side the certificate drifts down with the diluted estimates: over $p\in[0,0.01]$ the threshold $\varepsilon_{-}-u$ falls from $0.2594$ to $0.2352$ ($\varepsilon_{+}-\varepsilon_{-}=0.0068$ against $u=\lambda\varepsilon_{+}/3=0.0173$, a factor of two and a half). On the other side the depolarizing floor raises the scored error of \emph{every} input, the leak included, by $+0.0115$ over the same interval, the faithful input paying $+0.0156$ by $p=0.02$. Their sum, $-0.0357$, exceeds the initial margin $+0.0334$. Detection therefore fails when the drift of the certificate and the noise floor together exceed the leak's advantage, and not because the certificate fails.
	
	The elementary circuit set behind the paper's three demonstrations (format comparison, witness test, and record check) is collected in Appendix~\ref{app:hwcircuits}.
	
	\begin{figure}[t]
		\includegraphics[width=\columnwidth]{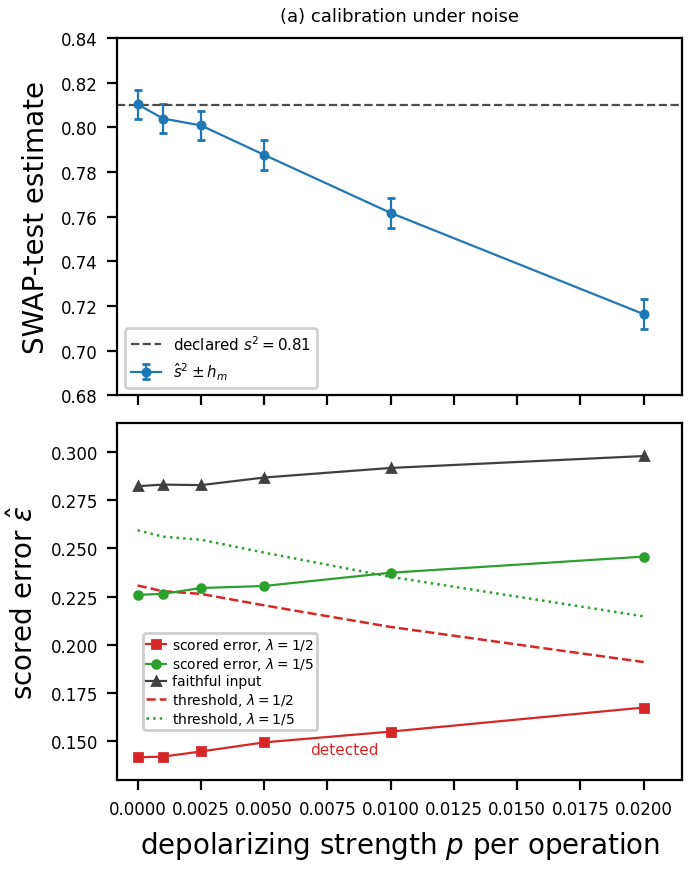}
		\caption{Noise-aware execution of the certification (Sec.~\ref{sec:cert}). (a) SWAP-test estimate $\hat s^{2}$ with Hoeffding half-width $h_m$ versus depolarizing strength $p$ (after every elementary operation; bit-flip readout error of the same strength; $m=2\times10^{5}$; dashed line: the \emph{declared} $s^{2}=0.81$). (b) Scored errors of the faithful input (triangles) and of leak mixtures with $\lambda=1/2$ (squares) and $\lambda=1/5$ (circles), against their certificate thresholds (dashed and dotted curves). The $\lambda=1/2$ leak stays detectable at every noise level shown (margin $0.0890\to0.0235$); the $\lambda=1/5$ leak is lost at $p=0.01$, where the drift of the certificate (threshold $0.2594\to0.2352$) and the depolarizing floor (leak error $0.2259\to0.2374$) together exceed the initial margin of $0.0334$.}
		\label{fig:noisecert}
	\end{figure}

	\section{Discussion}\label{sec:discussion}
	
	\medskip
	\noindent\textbf{Theorem 7 (the blind spot).} Call a protocol \emph{committed} to the basis if every operation it applies commutes with the dephasing $\Phi$ of that basis; equivalently, its operations are block-diagonal, so its outcomes depend only on $\Phi(\rho)$. \emph{Let two inputs satisfy $\Phi(\rho_A)=\Phi(\rho_B)$, and let $\rho_A,\rho_B$ have orthogonal supports. Then:}
	\begin{itemize}
		\item[(i)] (No repair.) \emph{Every committed protocol which ---any number of copies, any adaptive scheme, any classical post-processing---produces identical class-conditional output distributions, and the minimal error equals that of the uninformed guess ($\frac{1}{2}$ at equal priors), at every sample size.}
		\item[(ii)] (Joint measurement.) \emph{One measurement that uses the relative phases of the blocks decides with certainty: the same one-shot instance has zero error, so the committed error is the largest a binary decision admits.}
		\item[(iii)] (Extremal pairs.) \emph{For pure inputs, the pairs with $\Phi(\rho_A)=\Phi(\rho_B)$ and $\rho_A\perp\rho_B$ are exactly those with equal weight in every block and block phases summing to zero---in a single qubit, the conjugate pairs $(|0\rangle+e^{i\varphi}|1\rangle)/\sqrt{2}$ and $(|0\rangle-e^{i\varphi}|1\rangle)/\sqrt{2}$; the pair $(|\Phi^+\rangle,|\Phi^-\rangle)$ is the two-qubit instance.}
	\end{itemize}
	\medskip
	
	Committed operations commute with the dephasing \emph{by definition}, $\Lambda\Phi=\Phi\Lambda$. The equality $\Phi(\rho_A)=\Phi(\rho_B)$ is therefore preserved at every stage of a committed protocol, on any number of copies: on $k$ copies $\Phi$ denotes the record-basis dephasing $\Phi^{\otimes k}$ of the joint input, and an adaptive committed protocol applies at each stage an instrument whose operations commute with it, so conditioning on any sequence of intermediate outcomes preserves the equality of the two dephased states by induction. A committed measurement reads $\rho$ exactly as it reads $\Phi(\rho)$ (Sec.~\ref{sec:dephasing-gap}), so all class-conditional statistics coincide, and two identical distributions leave no decision better than the uninformed guess. If the supports are orthogonal, the projection onto them decides a single copy with certainty. For pure states, equality of the $\Phi$-images makes the two states agree block by block up to one relative phase per block, $P_k|\psi_B\rangle=e^{i\varphi_k}P_k|\psi_A\rangle$ for every $k$, and orthogonality constrains these phases through $\langle\psi_A|\psi_B\rangle=\sum_k e^{i\varphi_k}\|P_k\psi_A\|^2=0$: in a single qubit the two terms cancel only at equal weights with relative phase $\pi$, the conjugate-pair form. The $Z$-committed error of the blind Bell task is exactly $\frac{1}{2}$ at every copy number, while the same pair declared against conjugate $X$ blocks dephases to two orthogonal states that a single product measurement separates. A blind spot is escaped only by a change of measurement basis, not by collecting more data.
	
	And the companion paper classifies which inputs need such a change, showing in particular that for single-qubit records and rank-two inputs some record basis is always lossless. In the companion's terms, a coherent readout faces a computable gap precisely where the classical features of the data collide.
	
	\emph{Application in quantum query algorithms.} The framework extends from state inputs to oracle queries, and the Deutsch--Jozsa promise problem \cite{deutsch1992} is its minimal instance. The two classes are the constant and the balanced Boolean functions on $n$ bits, with uniform priors within each class and equal class priors. A committed query---a computational-basis point query, the extreme case of a block-diagonal readout---returns one bit whose distribution is $\mathrm{Ber}(\tfrac{1}{2})$ under both classes (half of the balanced functions take either value at any fixed point), so every committed one-shot protocol errs with the blind value $\tfrac{1}{2}$. A coherent query prepares the register in $|+\rangle^{\otimes n}$ with the answer qubit in $|-\rangle$; the oracle maps the constant class to $\pm|+\rangle^{\otimes n}$ and the balanced class into its orthogonal complement. The final Hadamard takes these to $\pm|0\rangle^{\otimes n}$ and its complement, and a computational-basis measurement decides with certainty. The class-level states are orthogonal in support, $\rho_C=|+\rangle\langle+|^{\otimes n}$ and $\rho_B=(I-|+\rangle\langle+|^{\otimes n})/(2^{n}-1)$. The coherence is prepared on the classifier's side: it does not change what the oracle carries, only what a single access to it resolves---Lemma~1, which constrains the processing of a fixed input, is not touched, because the committed and the coherent queries are two different input formats for the same oracle. The committed value is that of the uninformed guess and the coherent value is zero, the algorithmic mirror of the blind spot (Theorem~7) and of the format comparison of Fig.~\ref{fig:hwcircuits}(a). Dephase the query register once, with strength $p$: $\mathcal{D}_p(\rho)=(1-p)\rho+p\,\mathcal{Z}(\rho)$, with $\mathcal{Z}$ the complete dephasing in the computational basis (the oracle is diagonal on the states used, so the dephasing may be applied before or after it with the same result). With $\rho_{C}(p)=\mathcal{D}_p(\rho_C)$ and $\rho_{B}(p)=\mathcal{D}_p(\rho_B)$, the Helstrom optimum on the dephased classes is
	\begin{equation}
		\varepsilon(p)=\tfrac{1}{2}\Bigl(1-\bigl\|\tfrac{1}{2}\rho_C(p)-\tfrac{1}{2}\rho_B(p)\bigr\|_1\Bigr)=\frac{p}{2},
	\end{equation}
	since $\bigl\||+\rangle\langle+|^{\otimes n}-(I-|+\rangle\langle+|^{\otimes n})/(2^{n}-1)\bigr\|_1=2$: at $p=0$ the coherent value $0$, at $p=1$ the committed value $\tfrac{1}{2}$ of a uniformly random point query, linear and independent of $n$ in between. The derivation is collected in Appendix~\ref{app:dj}.
	
	Therefore, the laws indicate where to direct effort. Preparation-side structure is the only resource that restores certainty, and it substitutes for repetition: a record of overlap $\kappa$ removes $\ln(1/\kappa)/\ln(1/s)$ copies from the budget, so engineering a resolving record is more effective than repeating a run. Encodings should be judged by the supports they realize, not by the expressivity of the ansatz: the encoding belongs to the dataset, fixed before any classifier exists \cite{schuld2019,havlicek2019,perez2020}. Readout should be built from the geometry when it is known (one single-vector problem per member, solved in closed form) and learned only when it is not. And the test must reproduce the input format: a circuit trained with structure that the test input does not carry learns resolution that will not be there \cite{huang2021}.
	
	In current mainstream research, quantum classifiers are usually analyzed at the level of the model (expressive power, trainability, generalization \cite{cerezo2021,bharti2022}) and are built in three stages (encoding, ansatz, training), each assessed largely empirically. The results above concern the layer beneath the model: what one shot of the input can certify, and what any circuit built on it can or cannot add. Three differences follow: 1. The quantum properties are located, and quantified, in the input rather than in the model class. Classical direct readout (computational-basis sampling and Pauli averages) is the extreme case of block-diagonal processing, commuting with full dephasing and what it forecloses is exactly the class of resolution quantified here. 2. An accuracy claim is meaningful only against the optimum of the declared input, and a measured error below that optimum witnesses an undeclared channel, not a stronger classifier. 3. For trained classifiers, the results delimit what training can achieve, not how to achieve it: the value of Theorem~4 is a bound for every circuit and is attained by the explicit construction, while a variational ansatz adds a non-negative gap and approaches the value from above \cite{farhi2018,lee2024,useche2025}. The present results supply the exact single-shot value the input admits, the record structure that defines it, and the readout conventions under which it is attained with probability one.
	
	\begin{table*}[t]
		\caption{Quantum features, where they are carried, and the exact statement attached to each.}
		\label{tab:features}
		\begin{ruledtabular}
			{\small\begin{tabular}{llll}
				feature & carried by & exact statement & classical counterpart \\
				\hline
				geometry & class states & $\varepsilon=\frac{1}{2}(1-\|\Delta\|_1)$; certainty iff orthogonal supports & outcome statistics \\
				record & input correlation & Enhance certainty & tags are read, not carried \\
				copies & tensor powers & error decays as $s^{2k}$; rate $\ln(1/\kappa)/\ln(1/s)$ & sample size \\
				coherence & off-block part & dephasing gap $g$ [Eqs.~\eqref{eq:cohgap},~\eqref{eq:cohform}] & no preferred-basis analogue \\
				readout comparison & off-block part & coherent readout is better by exactly $g$; $g=0$ immune, $g=\frac12$ blind & be worse by exactly $g$ \\
			\end{tabular}}
		\end{ruledtabular}
	\end{table*}

	Therefore, the laws separate two kinds of quantum advantage in decision tasks. Statistical advantages are realized over repeated runs: faster learning, a smaller sample complexity, sharper estimates. They are bounded by information quantities of the kind used here, and they are invisible in a single shot. Structural advantages exist one shot at a time, and no circuit can create them (Lemma~1). They include orthogonal supports, records carried with the sample, and resolution supplied jointly by object and record. The laws above quantify this second kind exactly (Table~\ref{tab:features}), and the blind spot shows that its absence cannot be repaired by data. For decision tasks, the informative comparison is therefore between inputs and readout formats, not between model classes. One-shot structure is one possibility on which quantum advantages can be stated. The local-versus-collective separation of quantum nonlocality without entanglement \cite{bennett1999} is an early witness that one-shot gaps are physical rather than artifacts of description. The record-carrying tasks of this paper place the same principle inside a classification pipeline.

	\emph{Quantum or classical: who dominates, and how the one converts into the other.} The dephasing gap turns a qualitative question---whether the quantum character of an input is essential, or a classical readout would decide just as well---into a number with a closed form [Eq.~\eqref{eq:cohform}]. Its two ends are theorem-level extremes: $g=0$ on the decoherence-immune inputs, where block-diagonal readout is already optimal, and $g=\frac12$ on the blind pairs of Theorem~7 (equal priors), where classical reading carries no class information and more data does not help. Decoherence degrades the advantage along the companion's two-sided band $pg\le\varepsilon(p)-\varepsilon(0)\le g$. The record overlap $\kappa$ interpolates between an index read at $\kappa=0$ and the blind value as $\kappa\to1$. Copies convert at the rate $\ln(1/\kappa)/\ln(1/s)$. The record basis (the format a classical readout must choose) can set $g$ to zero, or leave a positive gap on every choice (companion paper). Whether the quantum readout is needed is a property of the input and of the record basis, not of the model.

	\section{Conclusions} 
	\emph{Conclusions.} The one-shot error of a quantum classifier is fixed by the quantum structure of the input and by the readout format, and by nothing else: no circuit, no ancilla, and no training procedure enters the attainable accuracy (Proposition~1, Lemma~1). Everything below follows from that starting point. It leaves two ways of raising what the input resolves, and the paper quantifies both.
	
	The first is repetition. Copies raise the information the input carries while leaving its structure untouched; the error then follows the exact Helstrom law in powers of the pair overlap, so the gain is a matter of sample size and the recordless budget $k^{\ast}(\varepsilon)$ of Eq.~\eqref{eq:15} is its price (Theorem~2). The second is purification. Attaching an identity record to each member and preparing the dataset once as a single coherent state changes the structure itself, and this change is physical rather than notational: the purified state carries coherence between the records of different members, which no classical label assignment---a one-hot encoding among them---possesses, and it replaces $N$ separate preparation runs by one coherent run at the price of the register, which in the minimal instance costs a single qubit (Theorem~3). Certifying that coherence is what the record-controlled readout does, and the advantage it opens is quantified by the dephasing gap $g$ of Eq.~\eqref{eq:cohform}: $g$ vanishes identically on the decoherence-immune inputs, where a block-diagonal readout is already optimal, and it is total on the blind pairs, where no sample size repairs the loss and only a change of record format escapes it (Theorem~7).
	
	Both routes are bounded from above by information. The class information the input carries sets a floor on every protocol, and no model---however expressive, however trained---can add resolution beyond it: a variational ansatz adds a non-negative gap and approaches the one-shot optimum from above, and a measured error below the declared bound witnesses an undeclared channel rather than a stronger classifier (Theorems~4, 5, and~6). In one shot, what a quantum classifier can decide is what state discrimination allows, extended by the physical status of the record.
	
	\begin{acknowledgments}
		This work is supported by the National Natural Science Foundation of China (NSFC) under Grant No.W2433037, the Natural Science Foundation of Anhui Province under Grant Nos. 2508085ZD001 and 2408085QA002, Scientific Research Projects of Anhui Provincial Department of Education under Grant Nos. 2025AHGXZK20126 and 2025AHGXZK50054.
	\end{acknowledgments}

			\appendix
		\section{Proof of Theorem 2}\label{app:copies}
		
		\noindent\textbf{Step 1.}
		By the normal-form argument of Sec.~\ref{sec:oneshot-limit} (any procedure acting	on a fixed input is a two-outcome POVM) a decision from $k$ copies	reduces to a POVM on the pair $\rho^{\otimes k},\sigma^{\otimes k}$, with	minimal error the Helstrom error of that pair \cite{helstrom1976}.
		
		\noindent\textbf{Step 2.}
		Both factorizations used in the main text are exact and hold for arbitrary normalized states (pure or mixed, any rank) on finite-dimensional spaces. For any states $\rho,\sigma$ on $\mathcal H$ and $\tau,\omega$ on $\mathcal K$,
		\begin{equation}
			F(\rho\otimes\tau,\sigma\otimes\omega)
			=F(\rho,\sigma)\,F(\tau,\omega)
			\label{eq:A1}
		\end{equation}
		[Refs.~\cite{uhlmann1976,jozsa1994}]; applied inductively, \eqref{eq:A1} gives	$F(\rho^{\otimes k},\sigma^{\otimes k})=F(\rho,\sigma)^k$. For pure	states $F(\rho,\sigma)=s^{2}$ with $s=|\langle\psi|\phi\rangle|$, which reproduces the elementary factorizations $\langle\psi|\phi\rangle^{k}$ and $F_k=s^{2k}$. For positive semidefinite operators, $\mathrm{ran}(A\otimes B)=\mathrm{ran}\,A\otimes\mathrm{ran}\,B$, since $(\rho\otimes\sigma)(u\otimes v)=(\rho u)\otimes(\sigma v)$; hence $\supp(\rho^{\otimes k})=(\supp\rho)^{\otimes k}$.
		
		\noindent\textbf{Step 3.}
		For two pure states with equal priors the minimal error is $p=\tfrac12(1-\sqrt{1-F})$ \cite{helstrom1976}. Substituting $F=s^{2k}$ gives Eq.~\eqref{eq:14}. The inequality $p_k\le\varepsilon$ is equivalent to $s^{2k}\le4\varepsilon(1-\varepsilon)$, i.e.,
		\begin{equation}
			k\;\ge\;\frac{\ln[4\varepsilon(1-\varepsilon)]}{2\ln s}
			\qquad(\ln s<0),
		\end{equation}
		which is Eq.~\eqref{eq:15}; the minimal integer copy number is its ceiling.
		
		\noindent\textbf{Step 4.}
		The quantum Chernoff bound \cite{audenaert2007} gives $p_k=e^{-k\xi+o(k)}$ with $\xi=-\ln\min_{0\le t\le1}\Tr[\rho^{t}\sigma^{1-t}]$. One has $\xi>0$ if and only if $\rho\neq\sigma$: for $\rho=\sigma$ the exponent vanishes and the error stays at its single-copy value $\frac12$ at every $k$; and $\xi=\infty$ exactly when the single-copy supports are orthogonal (perfect single-copy discrimination).
		
		\noindent\textbf{Step 5.}
		Since $\rho^{\otimes k}\sigma^{\otimes k}=(\rho\sigma)^{\otimes k}$,
		\begin{equation}
			\Tr\!\left[\rho^{\otimes k}\sigma^{\otimes k}\right]
			=\left(\Tr[\rho\sigma]\right)^{k},
		\end{equation}
		which vanishes if and only if $\Tr[\rho\sigma]=0$, i.e., if and only if	the single-copy supports are orthogonal. Hence no finite $k$ attains certainty for overlapping encodings, and the exceptional point ($p_{\rm err}=0$) is isolated. $\square$

		\section{Proofs of Lemma 1 and Theorem 3}\label{app:crossing}
		
		\noindent\textbf{Step 1.}
		By the normal form established in Sec.~\ref{sec:oneshot-limit}, any single-copy protocol---with	arbitrary circuits, intermediate measurements, feed-forward, and classical post-processing---induces a POVM $\{F_m\}$ on the joint	input, so the outcome statistics for input state $\rho\otimes\chi$ read $p_m=\Tr[F_m(\rho\otimes\chi)]$. Define $O_m=\Tr_{\rm aux}[(I\otimes\chi)F_m]$. Then: (i) $p_m=\Tr[O_m\rho]$, since $\Tr[O_m\rho]=\Tr[(I\otimes\chi)F_m(\rho\otimes I)]=\Tr[F_m(\rho\otimes\chi)]$; (ii) $O_m\ge0$, since $\langle\varphi|O_m|\varphi\rangle = \Tr[(|\varphi\rangle\langle\varphi|\otimes\chi)F_m]\ge0$; (iii)	$O_m\le I$, since	$\langle\varphi|O_m|\varphi\rangle\le\Tr[|\varphi\rangle\langle\varphi|\otimes\chi]=1$; (iv) $\sum_mO_m=\Tr_{\rm aux}[(I\otimes\chi)]=I$, using $\Tr\chi=1$.	Hence $\{O_m\}$ is a legitimate POVM on the system with identical statistics. The same argument applies to any number of copies and to	adaptive strategies, by taking the joint input to be $\rho^{\otimes k}\otimes\chi^{\otimes k}$ and the POVM $\{F_m\}$ on the	full joint space.
		
		\noindent\textbf{Step 2 (Criterion).}
		For a pure classical record, $\supp(\rho\otimes|k\rangle\langle k|) =\supp\rho\,\otimes\,{\rm span}\{|k\rangle\}$. For subspaces $U,V\subseteq\mathcal H$ and $A,B\subseteq\mathcal K$, the product supports $U\otimes A$ and $V\otimes B$ are orthogonal if and only if $U\perp V$ or $A\perp B$: indeed, if neither, there exist $u\in U$, $v\in V$, $a\in A$, $b\in B$ with $\langle u|v\rangle\langle a|b\rangle\neq0$. With	$A={\rm span}\{|k_i\rangle\}$, $B={\rm span}\{|k_j\rangle\}$, one has $A\perp B$ if and only if $k_i\neq k_j$, which yields	Eq.~\eqref{eq:separate}. For general (possibly quantum and mixed) references the criterion is the support-orthogonality of Proposition~1 applied to the joint states, verbatim.
		
		\noindent\textbf{Step 3 (Sufficiency).}
		Define the per-record regions $W^A_k={\rm span}\bigcup_{i\colon k_i=k}\supp\rho_i$ and $W^B_k={\rm span}\bigcup_{j\colon k_j=k}\supp\sigma_j$. The separation condition \eqref{eq:separate} makes every cross pair on the same record non-conflicting, hence $W^A_k\perp W^B_k$ for every $k$. Consider the joint two-outcome POVM
		\begin{equation}
			\Pi=\bigoplus_k\Pi_{W^A_k}\otimes|k\rangle\langle k| ,
			\qquad I-\Pi .
		\end{equation}
		For a class-$A$ member, the input state has support in $W^A_{k_i}\otimes{\rm span}\{|k_i\rangle\}\subseteq{\rm supp}\,\Pi$, so the first outcome occurs with probability one; for a class-$B$ member the support lies in the orthogonal complement, so the second does. The decision is one projective measurement, with no residual probability. A circuit realizing it follows from Neumark's theorem \cite{neumark1940}; the block-diagonal form $\bigoplus_k\Pi_{W^A_k}$ is the controlled construction one would build in practice. The one-bit case is the special case in which the two regions are the whole spaces distinguished by the tag qubit.
		
		\noindent\textbf{Step 4 (No-Go).}
		If a conflicting pair carries the same record, then	$\supp(\rho\otimes|k\rangle)$ and $\supp(\sigma\otimes|k\rangle)$ have a nonzero overlap (the system parts do, and the tags coincide), so the input states fail the criterion of Proposition~1: no measurement separates them with certainty. If the two inputs are identical states $\theta$, then no POVM can succeed on both	simultaneously: $\Tr[M_A\theta]=1$ and $\Tr[M_B\theta]=1$ would give $\Tr[(M_A+M_B)\theta]=2$, contradicting $\Tr\theta=1$. $\square$

		\section{Proofs of Theorems 4 and 5}\label{app:bounds}
		
		\noindent\textbf{Step 1 (normal form).}
		Any protocol acting on the (possibly multi-copy) input (circuits, intermediate measurements, feed-forward, classical post-processing) induces a POVM on that input: each stage is an instrument, instruments compose, and the outcome probabilities of the composition are linear in the input state. For a single input, the optimal error of the prior-weighted states $\pi_A\varrho_A^{d}$, $\pi_B\varrho_B^{d}$ is the Helstrom error, attained by the Helstrom measurement \cite{helstrom1976}. This is the normal form established in Sec.~\ref{sec:oneshot-limit}.
		
		\noindent\textbf{Step 2 (block decomposition).}
		Readable records give every input a definite record value, so the class averages are mixtures with no coherences between values: $\varrho_A^{d}=\sum_kp(k|A)\,\tau_A^k\otimes|k\rangle\langle k|$, with $p(k|A)=\sum_{i\in A:\,k_i=k}p_i$ (similarly for $B$). The difference of the prior-weighted states is therefore block-diagonal,
		\begin{equation}
			\pi_A\varrho_A^{d}-\pi_B\varrho_B^{d}
			=\sum_k\bigl(a_k\tau_A^k-b_k\tau_B^k\bigr)\otimes|k\rangle\langle k| ,
			\label{eq:Ablock}
		\end{equation}
		with $a_k=\pi_Ap(k|A)$, $b_k=\pi_Bp(k|B)$, so that $\sum_kw_k=\sum_k(a_k+b_k)=1$. The trace norm is additive over the blocks, $\|\sum_kX_k\otimes|k\rangle\langle k|\|_1=\sum_k\|X_k\|_1$, and the triangle inequality $\|a_k\tau_A^k-b_k\tau_B^k\|_1\le w_k$ shows that $\varepsilon_k$ is the Helstrom error of the residual pair under the conditional priors $a_k/w_k$ and $b_k/w_k$, with $\varepsilon_k\in[0,\frac12]$. Using $\sum_kw_k=1$ and the additivity, $\sum_kw_k\varepsilon_k =\frac12\bigl(1-\sum_k\|a_k\tau_A^k-b_k\tau_B^k\|_1\bigr) =\varepsilon$, which is Eq.~\eqref{eq:blockbound}. The positive part of a block-diagonal operator is block-diagonal, so the global Helstrom POVM is blockwise: the two-stage procedure (read the record, then apply the block measurement) realizes it, and no joint measurement can improve on it. Likewise, coarse-graining merges record values through a channel $\Lambda$ on the record register, and data processing gives $\|\Lambda(\Delta)\|_1\le\|\Delta\|_1$: refining the records cannot increase $\varepsilon$. Special cases: single-sided blocks give $\varepsilon_k=0$ (Theorem 3); one block reduces to the Helstrom error; the erased block of the erasure model carries the pair $(\varrho_A,\varrho_B)$ with weight $1-\eta$.
		
		\noindent\textbf{Step 3 (information bound).}
		Let $D$ denote the data available to the protocol---a single input or $n$ copies. By Step~1 any protocol on $D$ induces a POVM on $D$, with classical output $M$; by the Holevo bound \cite{holevo1973}, $I(Y;M)\le I(Y;D)$. Fano's inequality for a binary label gives $H(Y|M)\le h_2(\varepsilon)$ \cite{fano1961}, hence
		\begin{equation}
			I(Y;M)=H(Y)-H(Y|M)\ge h_2(\pi_A)-h_2(\varepsilon),
		\end{equation}
		which is Eq.~\eqref{eq:infobound}. $\square$

		\section{Reduction to a POVM on the test input}\label{app:povm}
		
		Throughout, the apparatus---the reference together with any ancillas of the classifier---is in a fixed state $\rho_{\mathcal{A}}$, and the test object in $\rho$. The classifier applies a unitary $U$ to the joint system and then performs a measurement with POVM elements $\{M_k\}$.
		
		\medskip
		\noindent\textbf{Lemma 2 (induced POVM).}
		\emph{The outcome statistics of the classifier are those of a POVM on the test object alone,}
		\begin{equation}
			\begin{split}
				\Lambda_k=\Tr_{\mathcal{A}}\Bigl[\bigl(I\otimes\sqrt{\rho_{\mathcal{A}}}\bigr)U^{\dagger}M_kU\bigl(I\otimes\sqrt{\rho_{\mathcal{A}}}\bigr)\Bigr] \\ \Lambda_k\ge0,\qquad \sum_k\Lambda_k=I.
				\label{eq:D1}
			\end{split}
		\end{equation}
		\medskip
		
		\noindent\emph{Proof.} By the Born rule, $p_k=\Tr\bigl[(\rho\otimes\rho_{\mathcal{A}})U^{\dagger}M_kU\bigr]$. Using the identity $\Tr[(A\otimes B)X]=\Tr\bigl[A\,\Tr_{\mathcal{A}}[(I\otimes B)X]\bigr]$ for operators $X$ on the joint space, this becomes $p_k=\Tr[\rho\Lambda_k]$ with $\Lambda_k$ as in \eqref{eq:D1}. Positivity holds because $\Lambda_k$ is the partial trace of the positive operator $\bigl(I\otimes\sqrt{\rho_{\mathcal{A}}}\bigr)U^{\dagger}M_kU\bigl(I\otimes\sqrt{\rho_{\mathcal{A}}}\bigr)$; completeness follows from $\sum_kM_k=I$, $U^{\dagger}U=I$ and $\Tr\rho_{\mathcal{A}}=1$. $\square$
		
		Three consequences, used in the main text, follow at once. First, the statistics depend on the apparatus only through the choice of $\{\Lambda_k\}$, so no apparatus can push the error below the Helstrom optimum of the test input: it selects the POVM but does not enlarge the set of available ones, and a bare test input is therefore classified by the Helstrom measurement of the prior-weighted class states. Second, $\Lambda_k$ does not depend on which test sample is presented, so the apparatus cannot be used to look up a label: even when the test object coincides with a dataset member, the joint state of test object and apparatus is a product and the member's label stored in the reference remains inaccessible. Third, Measuring the apparatus first and choosing the test measurement according to the outcome yields a convex combination of POVMs, whose error is the corresponding average and hence no better than that of the best single POVM.
		
		A trained parameterized circuit followed by a measurement is an instance of Lemma~2 with a fixed ancilla, so conditioning on the realized dataset $\mathcal{D}$ leaves a POVM $\Lambda_k(\mathcal{D})$ and averaging over $\mathcal{D}$ leaves a POVM; hence $\varepsilon\ge\mathbb{E}_{\mathcal{D}}[\varepsilon_{\rm opt}(\mathcal{D})]$, with equality attainable when training identifies the geometry. Conversely, every POVM on the test object admits a Naimark dilation with a fixed ancilla and a unitary, so nothing is lost by modelling the classifier as a fixed apparatus: the reference picture and a variational implementation are equivalent in attainable error, and differ only in whether the dataset is stored coherently or in classical parameters.

		\section{Proof of Theorem 6}\label{app:thm6}
		
		Throughout $A=\hat s^{2}$, $B=\hat\kappa^{2}$, $L=\ln(4/\delta)$, and $\mathcal{E}$ is the event of Eq.~\eqref{eq:certestimates}, of probability at least $1-\delta$, on which $|s^{2}-A|\le h_m$ and $|\kappa^{2}-B|\le h_m$, with $h_m^{2}=2L/m$. Statements below are conditional on $\mathcal{E}$ unless a probability is given explicitly.
		
		\noindent\textbf{Step 1 (certificate).}
		On $\mathcal{E}$ one has $x_{-}\le s^{2}\kappa^{2}\le x_{+}$. If $A-h_m$ and $B-h_m$ are nonnegative, then $x_{-}=(A-h_m)(B-h_m)$ is a product of a number at most $s^{2}$ and a number at most $\kappa^{2}$, hence at most $s^{2}\kappa^{2}$; otherwise $x_{-}=(A-h_m)_{+}(B-h_m)_{+}=0\le s^{2}\kappa^{2}$. At the upper end, $A+h_m\ge s^{2}$, $B+h_m\ge\kappa^{2}$ and $s^{2}\kappa^{2}\le1$ give $x_{+}=\min\{1,(A+h_m)(B+h_m)\}\ge s^{2}\kappa^{2}$. Since $x\mapsto\frac12(1-\sqrt{1-x})$ is increasing on $[0,1]$, this yields $\varepsilon_{-}\le\varepsilon(s,\kappa)\le\varepsilon_{+}$ on $\mathcal{E}$, which is (i).
		
		\noindent\textbf{Step 2 (width condition).}
		We first record a consequence of the bound on $m$. The bound \eqref{eq:certcost} implies $m\ge18L$, because $(s^{2}+\kappa^{2}+1)^{2}\ge1$ and $(1-x_{+})\lambda^{2}\varepsilon_{+}^{2}\le\frac14$. So $h_m^{2}=2L/m\le\frac19$ and $h_m\le\frac13$ and multiplied out, it is equivalent to
		\begin{equation}
			\lambda\varepsilon_{+}\sqrt{1-x_{+}}\;\ge\;\frac32\,h_m\,(s^{2}+\kappa^{2}+1),
			\label{eq:E1}
		\end{equation}
		\emph{Claim.} $\hat s^{2}>h_m$ and $\hat\kappa^{2}>h_m$; hence $x_{-}>0$, and only the case of two positive factors occurs below.
		
		\emph{Proof of the claim.} Suppose $A\le h_m$. Then $x_{+}=\min\{1,(A+h_m)(B+h_m)\}\le(A+h_m)(B+h_m)\le2h_m(B+h_m)$ and $\varepsilon_{+}=\frac12(1-\sqrt{1-x_{+}})\le x_{+}/2$, so the left side of \eqref{eq:E1} is at most $\lambda h_m(B+h_m)$, while $s^{2}+\kappa^{2}+1\ge(A-h_m)+(B-h_m)+1\ge B+1-2h_m$. Hence $\lambda(B+h_m)\ge\frac32(B+1-2h_m)$, i.e. $B(\lambda-\frac32)\ge\frac32-h_m(3+\lambda)$. The left side is nonpositive, so $h_m(3+\lambda)\ge\frac32$, that is $h_m\ge1.5/(3+\lambda)>0.375$, contradicting $h_m\le\frac13$. Interchanging $A$ and $B$ gives the second inequality. $\square$
		
		By the claim $x_{-}=(A-h_m)(B-h_m)$, and
		\begin{equation}
			x_{+}-x_{-}\le(A+h_m)(B+h_m)-(A-h_m)(B-h_m)=2h_m(A+B),
		\end{equation}
		while on $\mathcal{E}$, $A+B\le s^{2}+\kappa^{2}+2h_m\le s^{2}+\kappa^{2}+1$ using $h_m\le\frac13$. Hence
		\begin{equation}
			\begin{aligned}
				\varepsilon_{+}-\varepsilon_{-}
				&=\frac{\sqrt{1-x_{-}}-\sqrt{1-x_{+}}}{2}\\
				&=\frac{x_{+}-x_{-}}{2\bigl(\sqrt{1-x_{-}}+\sqrt{1-x_{+}}\bigr)}\\
				&\le\frac{x_{+}-x_{-}}{4\sqrt{1-x_{+}}}
				\le\frac{h_m\,(s^{2}+\kappa^{2}+1)}{2\sqrt{1-x_{+}}},	
			\end{aligned}	
		\end{equation}
		using $\sqrt{1-x_{-}}\ge\sqrt{1-x_{+}}$. The last expression is at most $\lambda\varepsilon_{+}/3$ exactly when
		\begin{equation}
			h_m\le\frac{2\lambda\varepsilon_{+}\sqrt{1-x_{+}}}{3(s^{2}+\kappa^{2}+1)},
		\end{equation}
		which is \eqref{eq:E1}, hence implied by the bound on $m$. This is the separation used in Step~4 and in (iii): $\varepsilon_{-}\ge\varepsilon_{+}-\frac13\lambda\varepsilon_{+}$.
		
		\noindent\textbf{Step 3 (false alarm).}
		A witness is declared when $\hat\varepsilon<\varepsilon_{-}-u$, so the false-alarm probability is $\Pr[\hat\varepsilon<\varepsilon_{-}-u]$. Let the $n$ scored inputs be drawn independently of the $m$ calibration pairs, and set $X_{i}=1$ when the $i$-th verdict is incorrect, abstentions counted as errors, so that $\hat\varepsilon=\frac{1}{n}\sum_{i=1}^{n}X_{i}$. On $\mathcal{E}$ a faithful input has $\mu=\varepsilon(s,\kappa)\in[\varepsilon_{-},\varepsilon_{+}]$, hence $\varepsilon_{-}-u\le\mu-u$ and $\{\hat\varepsilon<\varepsilon_{-}-u\}\subseteq\{\hat\varepsilon<\mu-u\}$: a false alarm requires the empirical rate to undershoot the true error by at least the margin $u$. Bernstein's inequality \cite{boucheron2013} bounds such an undershoot,
		\begin{equation}
			\Pr\bigl[\hat\varepsilon\le\mu-t\bigr]\le\exp\Bigl[-\frac{nt^{2}}{2\sigma^{2}+2t/3}\Bigr],
		\end{equation}
		with $\sigma^{2}=\mu(1-\mu)$. Since $x(1-x)$ increases on $[0,\frac12]$ and $\mu\le\varepsilon_{+}=\frac12(1-\sqrt{1-x_{+}})\le\frac12$, we have $\sigma^{2}\le\varepsilon_{+}(1-\varepsilon_{+})$; at $t=u=\lambda\varepsilon_{+}/3$ this gives $2\sigma^{2}+2t/3\le2\varepsilon_{+}(1-\varepsilon_{+})+2\varepsilon_{+}/9\le\frac{20}{9}\varepsilon_{+}$. Hence
		\begin{equation}
			\Pr\bigl[\hat\varepsilon<\varepsilon_{-}-u\bigr]\le\exp\Bigl[-\frac{9nu^{2}}{20\varepsilon_{+}}\Bigr]=\exp\Bigl[-\frac{n\lambda^{2}\varepsilon_{+}}{20}\Bigr],
		\end{equation}
		using $u^{2}=\lambda^{2}\varepsilon_{+}^{2}/9$; this is at most $\delta'$ once $n\ge20\ln(1/\delta')/(\lambda^{2}\varepsilon_{+})$. A false alarm requires either a failure of $\mathcal{E}$ or the tail above, so its probability is at most $\delta+\delta'$.
		
		\noindent\textbf{Step 4 (detection).}
		Under the leak the scored error has mean $\mu=(1-\lambda)\varepsilon(s,\kappa)\le(1-\lambda)\varepsilon_{+}$, and the threshold is $\varepsilon_{-}-u$. By Step~2, $\varepsilon_{-}\ge\varepsilon_{+}-\frac13\lambda\varepsilon_{+}$, so
		\begin{equation}
			(\varepsilon_{-}-u)-\mu\;\ge\;\Bigl(\varepsilon_{+}-\frac{\lambda\varepsilon_{+}}{3}\Bigr)-\frac{\lambda\varepsilon_{+}}{3}-(1-\lambda)\varepsilon_{+}=\frac{\lambda\varepsilon_{+}}{3}=u:
		\end{equation}
		the threshold exceeds the mean by at least $u$, and no witness means $\hat\varepsilon\ge\mu+u$. Writing $g=(\varepsilon_{-}-u)-\mu\ge u$ (and $g\le\varepsilon_{+}$), the Bernstein bound in the upper direction gives
		\begin{equation}
			\begin{split}
				\Pr[\text{no witness}]\le\exp\Bigl[-\frac{ng^{2}}{2\sigma^{2}+2g/3}\Bigr]\\ \le\exp\Bigl[-\frac{nu^{2}}{2\sigma^{2}+2u/3}\Bigr]\\ \le\exp\Bigl[-\frac{9nu^{2}}{20\varepsilon_{+}}\Bigr],
			\end{split}
		\end{equation}
		where we used that $g\mapsto g^{2}/(2\sigma^{2}+2g/3)$ is increasing for $g>0$, and that $\sigma^{2}=\mu(1-\mu)\le\varepsilon_{+}(1-\varepsilon_{+})$ with $\mu\le\varepsilon_{+}$. This is at most $\delta''$ once $n\ge20\ln(1/\delta'')/(\lambda^{2}\varepsilon_{+})$. Counting also the certificate failure $\delta$, the leak is detected with probability at least $1-\delta-\delta''$, which completes (ii); the two sample sizes are collected in Eq.~\eqref{eq:certcost}.
		
		\noindent\textbf{Step 5 (optimal scaling).}
		The leak leaves the calibration copies untouched, so these are identical in law under the two hypotheses and a test of them acts on the $n$ scored outcomes alone: for a faithful input these are Bernoulli with mean $\mu\in[\varepsilon_{-},\varepsilon_{+}]$, and under the leak with mean $(1-\lambda)\mu$, so both sides are composite. Since $D_{\rm KL}(\mathrm{Ber}(p)\,\|\,\mathrm{Ber}(q))$ increases in $p$ and decreases in $q$ for $p>q$, while every faithful mean exceeds every leak mean by at least $\varepsilon_{-}-(1-\lambda)\varepsilon_{+}\ge\frac23\lambda\varepsilon_{+}>0$, the least favorable pair is the corner
		\begin{equation}
			D=D_{\rm KL}\bigl(\mathrm{Ber}(\varepsilon_{-})\,\|\,\mathrm{Ber}((1-\lambda)\varepsilon_{+})\bigr),
		\end{equation}
		and every test of the two hypotheses must also decide this pair. For any test the sum of its two error probabilities is at least $1-\mathrm{TV}(P^{\otimes n},Q^{\otimes n})$, the minimum being attained by the likelihood-ratio test, and this total cannot fall below $\frac12e^{-nD}$. Indeed, with $F$ the squared fidelity, $F(\rho,\sigma)=\|\sqrt\rho\sqrt\sigma\|_1^2$, the total-variation--fidelity relation $\mathrm{TV}\le\sqrt{1-F}$, multiplicativity $F(P^{\otimes n},Q^{\otimes n})=F(P,Q)^{n}$, and $-\ln F\le D$---all three in the squared-fidelity convention of \cite{fuchs1999}---give $1-\mathrm{TV}\ge1-\sqrt{1-F^{n}}\ge\frac12F^{n}\ge\frac12e^{-nD}$, the two-point method of \cite{lecam1973}. A total failure probability of at most $\nu$ therefore requires
		\begin{equation}
			n\;\ge\;\frac{\ln[1/(2\nu)]}{D}.
		\end{equation}
		The width condition confines the gap $\Delta=\varepsilon_{-}-(1-\lambda)\varepsilon_{+}=t\lambda\varepsilon_{+}$ to $t\in[\frac23,1]$; expanding the divergence at $q=(1-\lambda)\varepsilon_{+}$ gives $D=\Delta^{2}/[2q(1-q)]+O(\Delta^{3})=t^{2}\lambda^{2}\varepsilon_{+}/[2(1-\varepsilon_{+})]+O(\lambda^{3}\varepsilon)$, that is, for $\lambda\varepsilon_{+}\le1$ to leading order in $\lambda$
		\begin{equation}
			D=c\,\frac{\lambda^{2}\varepsilon}{2(1-\varepsilon)}+O(\lambda^{3}\varepsilon),\qquad c=t^{2}\in[\tfrac49,1],\quad \varepsilon\in[\varepsilon_{-},\varepsilon_{+}].
		\end{equation}
		With $M=\max\{\ln(1/\delta'),\ln(1/\delta'')\}$, the sufficient size $n_{\rm suf}=20M/(\lambda^{2}\varepsilon_{+})$ and the necessary size $n_{\rm nec}=\ln[1/(2\nu)]/D$ therefore satisfy
		\begin{equation}
			\frac{n_{\rm suf}}{n_{\rm nec}}=\frac{10\,c\,(\varepsilon/\varepsilon_{+})\,M}{(1-\varepsilon)\,\ln[1/(2\nu)]}\;\le\;\frac{20\,M}{\ln[1/(2\nu)]},
		\end{equation}
		using $c\le1$, $\varepsilon/\varepsilon_{+}\in[1-\lambda/3,1]$ and $\varepsilon\le\frac12$; the ratio is bounded once the confidence levels are fixed. The $\lambda^{-2}\varepsilon^{-1}$ scaling of the witness test is thus optimal up to constants, which is (iii). $\square$
		
		\emph{Remark (what is and is not tight).} Theorem~6 is a statement about scaling rather than about constants. The sizes in Eq.~\eqref{eq:certcost} are sufficient but not constant-optimal---the Bernstein tails of Steps~3--4 and the fidelity route of Step~5 are deliberately elementary---and the necessary size in (iii) is stated with the Kullback--Leibler divergence rather than the smaller Chernoff information. What is tight is the $\lambda^{-2}\varepsilon^{-1}$ scaling: the sufficient and necessary sizes bracket the minimal sample size, and their ratio is bounded above and below by quantities that depend on the confidence levels alone. Constants are therefore comparable only at fixed $\delta,\delta',\delta'',\nu$, and only up to a factor.
		
		\section{Circuit set of the single-shot demonstration}\label{app:hwcircuits}
		
\begin{figure}[t]
			\includegraphics[width=\columnwidth]{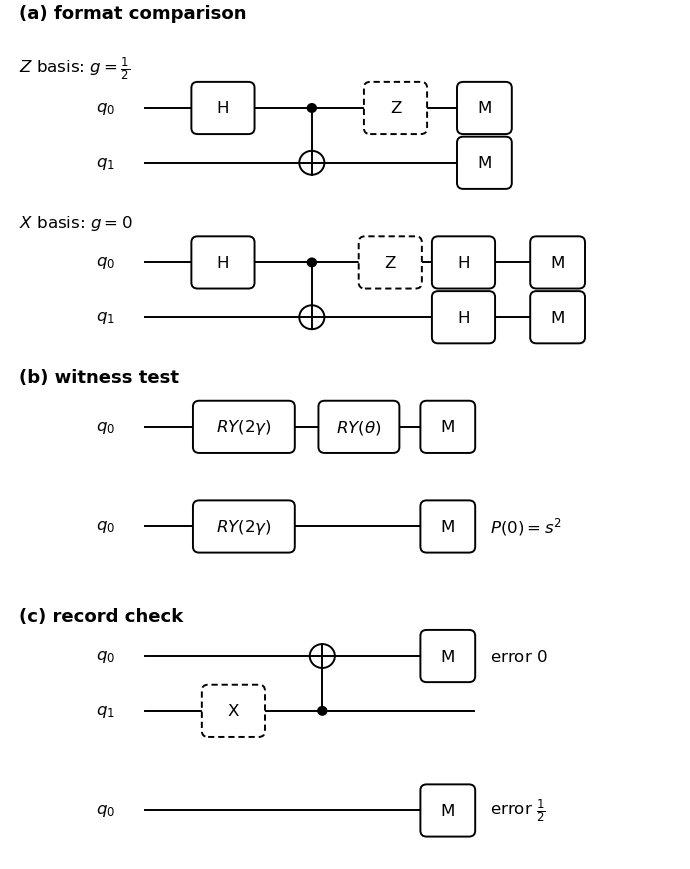}
			\caption{Elementary circuit set of the single-shot demonstration. (a) Format comparison of Theorem~7: the Bell pair presented in the $Z$ and in the $X$ record basis; the dashed $Z$ toggles between the two members of the pair, and the two formats are read with gaps $g=\frac{1}{2}$ and $g=0$. (b) Witness test of Theorem~6: the preparation $RY(2\gamma)$, with $\gamma=\arccos 0.9$, places a member at the overlap $s^{2}=0.81$, the witness rotation $RY(\theta)$, fixed by the eigenvector of the pair, aligns it with the readout, and the probe returns $s^{2}$ as a single measured frequency. (c) Record check of Theorem~3: one CNOT copies the record value ($k=0,1$; dashed $X$) onto the object, whose single measurement then decides, whereas the bare object carries no resolution and leaves error $\frac{1}{2}$ at equal priors. The readout calibrations complete the set.}
			\label{fig:hwcircuits}
		\end{figure}

		Figure~\ref{fig:hwcircuits} collects the elementary circuit set on which the three demonstrations rest: the format comparison of Theorem~7 (a Bell pair presented in the $Z$ and in the $X$ record basis), the witness test of Theorem~6 (a preparation in the two Helstrom eigenstates of the pair, the witness rotation, and the probe that returns $s^{2}$ as a single measured frequency), and the record check (one CNOT copies the record value onto the object, whose measurement then decides). Every circuit uses only $H$, $X$, $Z$, $RY$, CNOT, and terminal measurements, none exceeds five elementary operations, and the readout calibrations (preparation of the computational states followed by direct measurement) complete the set. The accompanying code release contains the scripts that prepare, submit, and analyze this set.
		
		\section{Derivation for the Deutsch--Jozsa instance}\label{app:dj}
		
		\emph{Setup.} The two classes are the constant functions $C=\{f\equiv0,\ f\equiv1\}$ and the balanced functions $B=\{f:\ |f^{-1}(1)|=2^{n-1}\}$ on $\{0,1\}^{n}$, with uniform priors within each class and equal class priors. The oracle acts as $U_f|x\rangle|y\rangle=|x\rangle|y\oplus f(x)\rangle$. With the answer qubit in $|-\rangle$ it reduces to a computational-basis phase operator on the query register, $U_f|x\rangle|-\rangle=(-1)^{f(x)}|x\rangle|-\rangle$, and therefore commutes with the complete dephasing $\mathcal Z$ used below. The query cost is $1$.
		
		\emph{Committed queries.} Any single point query returns $r=f(x)$ for a protocol-chosen $x$; write $P_C$ and $P_B$ for the response distributions under the two classes. Under $C$, $P(r=1)=\tfrac12$ (the two members contribute equally); under $B$, $P(r=1)=\binom{2^{n}-1}{2^{n-1}-1}/\binom{2^{n}}{2^{n-1}}=2^{n-1}/2^{n}=\tfrac12$. The response distribution is $\mathrm{Ber}(\tfrac12)$ under both classes, so the optimal decision rule, randomized or not, errs with $\tfrac12\bigl(1-\|\tfrac12P_C-\tfrac12P_B\|_1\bigr)=\tfrac12$.
		
		\emph{Coherent query.} With query state $|+\rangle^{\otimes n}$ the oracle produces $|\varphi_f\rangle=2^{-n/2}\sum_x(-1)^{f(x)}|x\rangle$. For $f\in C$, $|\varphi_f\rangle=\pm|+\rangle^{\otimes n}$; for $f\in B$, $\langle+|^{\otimes n}|\varphi_f\rangle=2^{-n}\sum_x(-1)^{f(x)}=0$, so the orthogonality holds memberwise. Since $H^{\otimes n}|+\rangle^{\otimes n}=|0\rangle^{\otimes n}$ and unitaries preserve orthogonality, measuring in the computational basis after the final Hadamard decides with certainty.
		
		\emph{Class-level states.} For the constant class, $\rho_C=|+\rangle\langle+|^{\otimes n}$ (the two members differ by a global phase). For the balanced class, $\langle x|\rho_B|y\rangle=2^{-n}\,\mathbb E_{f\in B}[(-1)^{f(x)+f(y)}]$: the diagonal entries are $2^{-n}$, and for $x\neq y$ the constraint $\sum_z(-1)^{f(z)}=0$ gives $\mathbb E[(-1)^{f(y)}\mid f(x)]=(-1)^{f(x)+1}/(2^{n}-1)$, hence the off-diagonal entries are $-1/[2^{n}(2^{n}-1)]$. These are the entries of $(I-|+\rangle\langle+|^{\otimes n})/(2^{n}-1)$, so the uniform balanced ensemble is isotropic on the orthogonal complement of $|+\rangle^{\otimes n}$:
		\begin{equation}
			\rho_B=\frac{I-|+\rangle\langle+|^{\otimes n}}{2^{n}-1}.
		\end{equation}
		
		\emph{Dephased interpolation.} With $\mathcal D_p(\rho)=(1-p)\rho+p\,\mathcal Z(\rho)$, $\mathcal Z(\rho_C)=I/2^{n}$ (all off-diagonal entries of $|+\rangle\langle+|^{\otimes n}$ are killed) and $\mathcal Z(\rho_B)=I/2^{n}$ (the diagonal of $\rho_B$ is uniform), so $\rho_C(p)=(1-p)|+\rangle\langle+|^{\otimes n}+pI/2^{n}$ and $\rho_B(p)=(1-p)(I-|+\rangle\langle+|^{\otimes n})/(2^{n}-1)+pI/2^{n}$. The maximally mixed terms cancel in the difference,
		\begin{equation}
			\tfrac12\rho_C(p)-\tfrac12\rho_B(p)=\frac{1-p}{2}\Bigl(|+\rangle\langle+|^{\otimes n}-\frac{I-|+\rangle\langle+|^{\otimes n}}{2^{n}-1}\Bigr),
		\end{equation}
		and the operator in parentheses has eigenvalue $1$ on $|+\rangle^{\otimes n}$ and $-1/(2^{n}-1)$ with multiplicity $2^{n}-1$, hence trace norm $2$. Therefore $\|\tfrac12\rho_C(p)-\tfrac12\rho_B(p)\|_1=1-p$ and
		\begin{equation}
			\varepsilon(p)=\frac12\Bigl(1-\bigl\|\tfrac12\rho_C(p)-\tfrac12\rho_B(p)\bigr\|_1\Bigr)=\frac{p}{2},
		\end{equation}
		which is the Helstrom optimum over all measurements, not only over threshold rules. At $p=1$ both classes are maximally mixed and the protocol is statistically identical to a uniformly random point query.
	
\end{document}